\documentclass[fleqn,usenatbib]{mnras}

\usepackage[T1]{fontenc}

\DeclareRobustCommand{\VAN}[3]{#2}
\let\VANthebibliography\thebibliography
\def\thebibliography{\DeclareRobustCommand{\VAN}[3]{##3}\VANthebibliography}

\usepackage{graphicx}	
\usepackage{amsmath}	
\usepackage{amssymb}	
\usepackage{orcidlink}

\usepackage{newtxtext,newtxmath}

\newcommand{\OIII}{[\ion{O}{III}]}
\newcommand{\Ha}{H$\alpha$}

\newcommand{\Lya}{Ly$\alpha$}

\newcommand{\NeIII}{[\ion{Ne}{III}]}
\newcommand{\OII}{[\ion{O}{II}]}

\newcommand{\CIII}{\ion{C}{III}]}
\newcommand{\CIV}{\ion{C}{IV}}
\newcommand{\NIII}{\ion{N}{III}]}
\newcommand{\NIV}{\ion{N}{IV}]}

\title[Strong UV line-emitters at $z > 9$]{The blueprint of primeval galaxy assembly: strong UV  line boosts tracing hard radiation fields unveiled in $z > 9$ JADES NIRCam galaxies}

\author[J.\@A.\@A.\@ Trussler et al.]{James A.\@ A.\@ Trussler\orcidlink{0000-0002-9081-2111},$^{1}$\thanks{E-mail: james.trussler@cfa.harvard.edu}
Daniel J.\@ Eisenstein\orcidlink{0000-0002-2929-3121},$^{1}$
William M.\@ Baker\orcidlink{0000-0003-0215-1104},$^{2}$ 
Andrew J.\@ Bunker\orcidlink{0000-0002-8651-9879},$^{3}$
\newauthor
Alex J.\@ Cameron\orcidlink{0000-0002-0450-7306},$^{4, 5}$
Courtney Carreira\orcidlink{0000-0001-6301-3667},$^{6}$
Christopher J.\@ Conselice\orcidlink{0000-0003-1949-7638},$^{7}$
Mirko Curti\orcidlink{0000-0002-2678-2560},$^{8}$
\newauthor
Qiao Duan\orcidlink{0009-0009-8105-4564},$^{9,10}$
Kevin Hainline\orcidlink{0000-0003-4565-8239},$^{11}$
Tobias J.\@ Looser\orcidlink{0000-0002-3642-2446},$^{1}$
Pierluigi Rinaldi\orcidlink{0000-0002-5104-8245},$^{12,13}$
Brant Robertson\orcidlink{0000-0002-4271-0364},$^{6,14}$
\newauthor
Sandro Tacchella\orcidlink{0000-0002-8224-4505},$^{9,10}$
Christina C.\@ Williams\orcidlink{0000-0003-2919-7495},$^{15}$
Joris Witstok\orcidlink{0000-0002-7595-121X}$^{4, 5}$
and Zihao Wu\orcidlink{0000-0002-8876-5248}$^{1}$
\\
$^1$Center for Astrophysics $|$ Harvard \& Smithsonian, 60 Garden St., Cambridge MA 02138 USA\\
$^2$DARK, Niels Bohr Institute, University of Copenhagen, Jagtvej 155A, DK-2200 Copenhagen, Denmark\\
$^3$Department of Physics, University of Oxford, Denys Wilkinson Building, Keble Road, Oxford OX1 3RH, UK\\
$^{4}$Cosmic Dawn Center (DAWN), Copenhagen, Denmark\\
$^{5}$Niels Bohr Institute, University of Copenhagen, Jagtvej 128, DK-2200, Copenhagen, Denmark\\
$^6$Department of Astronomy and Astrophysics University of California, Santa Cruz, 1156 High Street, Santa Cruz CA 96054, USA\\
$^7$Jodrell Bank Centre for Astrophysics, University of Manchester, Oxford Road, Manchester M13 9PL, UK\\
$^8$INAF, Osservatorio di Astrofisica e Scienza dello Spazio, Via P. Gobetti 93/3, I-40129 Bologna, Italy\\
$^{9}$Kavli Institute for Cosmology, University of Cambridge, Madingley Road, Cambridge, CB3 0HA, UK\\
$^{10}$Cavendish Laboratory, University of Cambridge, 19 JJ Thomson Avenue, Cambridge, CB3 0HE, UK\\
$^{11}$Steward Observatory, University of Arizona, 933 N. Cherry Avenue, Tucson, AZ 85721, USA\\
$^{12}$Department of Astronomy, The University of Texas at Austin, Austin, TX 78712, USA\\
$^{13}$Cosmic Frontier Center, The University of Texas at Austin, Austin, TX 78712, USA\\
$^{14}$Institute of Astronomy, University of Cambridge, Madingley Road, Cambridge CB3 0HA, UK\\
$^{15}$NSF National Optical-Infrared Astronomy Research Laboratory, 950 North Cherry Avenue, Tucson, AZ 85719, USA\\
}

\date{Accepted XXX. Received YYY; in original form ZZZ}

\pubyear{2026}

\begin{document}
\label{firstpage}
\pagerange{\pageref{firstpage}--\pageref{lastpage}}
\maketitle

\begin{abstract}
The first stars and black holes power extremely hard radiation fields, traceable through high ionisation emission lines in the ultraviolet. We conduct a photometric search for such signatures of massive star formation / AGN activity at $z > 9$, identified through subtle photometric boosts by high equivalent width UV lines in deep JADES NIRCam medium-band photometry. Adopting a model with strong, flexible nebular continuum emission, we identify three UV line-emitter candidates by a notable improvement in fit ($\Delta \chi^2 > 9$) when including the \CIV\ $\lambda\lambda 1548, 1550$, \ion{O}{III}] $\lambda\lambda 1661, 1666$ and \CIII\ $\lambda\lambda1907, 1909$ lines in the photometric fitting procedure applied to the parent sample of 224 galaxies. Our UV line-emitter candidates are inferred to exhibit strong \CIV\ emission, with $\mathrm{EW_{C\ IV}} \approx 50\textrm{--}150$~\AA, exceeding the highest \CIV\ equivalent widths surveyed spectroscopically at $z > 10$ so far. This extreme line emission indicates hard radiation fields, demanding both early chemical enrichment and the energetic ionising photons from massive stars / AGN, with the high ionising photon production efficiencies inferred $\log\, (\xi_\mathrm{ion}/(\mathrm{Hz\ erg^{-1}})) \approx 26.3$ powering strong nebular continuum emission with UV slope $\beta \approx -2$. Moreover, our candidates are compact with UV effective radii $R_\mathrm{e,\ F200W} \lesssim 150$~pc, suggesting that strong UV line emission may be common in compact, bright $z > 9$ galaxies. Deep medium-band imaging on cluster fields can identify Population III candidates through \ion{He}{II} $\lambda1640$ line boosting, but photometrically distinguishing between pristine systems and massive stars / AGN will be challenging. Thus imaging can efficiently guide us towards extreme sites of primeval galaxy assembly at cosmic dawn.


\end{abstract}




\section{Introduction} \label{sec:intro}

\emph{JWST} is bringing us ever closer to the onset of cosmic history, the era of first galaxy genesis, hallmarked by extremely hard radiation fields powered by the first stars and black holes \citep{Nakajima2022}. Breaking past the long-standing $z\sim{10}\textrm{--}11$ barrier encountered by \emph{HST} \citep[Hubble Space Telescope,][]{Zheng2012, Coe2013, Ellis2013, Zitrin2014, Oesch2016}, the redshift frontier currently stands at $z \sim 14$ \citep{Carniani2024, Carniani2025, Carniani2026, Naidu2026}, a mere 300 million years after the Big Bang. Teeming with galaxies, some of which are unexpectedly bright and massive \citep{Finkelstein2023, Finkelstein2024, Conselice2025}, the $z > 9$ Universe, previously unaccessed by spectroscopy \citep{Zitrin2015, Oesch2016, Hashimoto2018, Larson2022, Bouwens2026}, is now being extensively explored. 

Indeed, rest-frame UV spectroscopy is delivering tremendous insights on the nature of the first galaxies, with the discovery of high ionisation lines such as \CIV\ $\lambda\lambda 1548, 1550$, \NIV\ $\lambda\lambda 1483, 1486$ and \ion{He}{II} $\lambda1640$ demanding hard radiation fields powered by massive star formation and/or AGN \citep{Nakajima2018, Nakajima2022, Arevalo-Gonzalez2025, Arevalo-Gonzalez2026}. Indeed, already early on in \emph{JWST}'s mission, NIRSpec \citep[Near Infrared Spectrograph,][]{Ferruit2022, Jakobsen2022} PRISM spectroscopy of GN-z11 transformed our understanding of early galaxy formation, displaying unexpectedly strong nitrogen emission, hinting at exotic ISM chemistry \citep{Bunker2023, Cameron2023}. Deep grating spectroscopy of the \NIV\ $\lambda\lambda1483, 1486$ doublet and \NIII\ quintuplet line ratios initially indicated high gas densities \citep{Senchyna2024}, consistent with the broad line region of AGN \citep[$n > 10^9$~cm$^{-3}$,][]{Maiolino2024}, although recent deeper spectra from the SPURS program revise this high density down \citep{Chen2026}. Furthermore, the SPURS spectra also reveal a broad component to \NIV\ $\lambda1486$ and P-Cygni features in \ion{N}{V}, \ion{Si}{IV} and \ion{C}{IV}, collectively possibly tracing stellar wind features driven by massive stars \citep{Chen2026}. The strong \CIII\ $\lambda\lambda 1907,1909$ and lack of oxygen emission in GS-z12 at $z=12.5$ instead indicates high carbon enhancement, consistent with chemical enrichment by Pop III supernovae \citep{DEugenio2024}. Moreover, the PRISM spectrum of the UV-bright GHZ2 at $z=12.34$ reveals a plethora of strong UV lines, indicating nitrogen enhancement and photoionisation by star formation and possibly an additional AGN component \citep{Castellano2024, Castellano2026}. GHZ9 at $z=10.14$ has a Chandra X-ray detection \citep{Kovacs2024}, is also nitrogen enhanced, with high equivalent width \NIV, \CIV\ and \OIII\ $\lambda\lambda 1661,1666$ emission indicating the presence of a hard AGN radiation field \citep{Napolitano2025}. Indeed, considering multiple UV/optical line ratio and equivalent width diagnostics, \citet{Zhu2026} find that the line emission in 7/8 of the nitrogen-enhanced galaxies in their sample is best described by photoionisation by AGN.

Combining insights from imaging and spectroscopy, \citet{Harikane2025} suggest a potential dichotomy amongst UV-bright $z > 9$ galaxies. Compact sources often display high equivalent width \NIV\ and/or \CIV\ emission ($\mathrm{EW_{N\ IV]}} > 10$~\AA), while extended sources do not, possibly highlighting two origins for the bright UV continuum emission. On the one hand, AGN activity and/or intense starbursts may be driving the compact, strong UV emission, while mergers may be responsible for the extended sources lacking high-ionisation UV lines. Spectroscopy of MoM-z14, a compact nitrogen-emitter at $z=14.44$, supports this scenario \citep{Naidu2026}. In contrast, GS-z11-1 at $z=11.28$ is compact, yet lacks nitrogen emission \citep{Scholtz2026}, highlighting the need for larger spectroscopic samples. Compiling a sample of $z > 10$ galaxies with NIRSpec/PRISM spectroscopy, \citet{Roberts-Borsani2026} demonstrate that \CIV\ emitters almost always have small UV effective radii, possibly attributable to concentrated young starbursts ($\lesssim 3$~Myr) that temporarily outshine the host galaxy. On the other hand, stacks of sources lacking \CIV\ emission still result in a \CIV\ non-detection, supporting a lull phase \citep{Looser2024, Looser2025, Looser2026a, Looser2026b, Simmonds2025} of relative inactivity outside of a starburst episode. Furthermore, \citet{Baker2026} study a sample of 51 galaxies at $4 < z < 9$ with NIRCam \citep[Near Infrared Camera,][]{Rieke2023b} imaging and NIRSpec PRISM spectroscopy, representatively spanning the star formation rate -- stellar mass plane, demonstrating a clear anticorrelation between recent rises in star formation and galaxy size, possibly due to central starbursts driving compact light profiles, which may also be powering the strong UV line emission.

In addition to the high-ionisation metal lines (e.g.\@ \CIV\ and \NIV) tracing hard radiation fields in metal-enriched conditions, strong \ion{He}{II} $\lambda 1640$ emission serves as the definitive Pop III indicator \citep{Schaerer2002, Schaerer2003, Raiter2010, Inoue2011, Zackrisson2011, Nakajima2022, Trussler2023, Maiolino2026}, signaling hard radiation fields in pristine systems. Indeed, strong \ion{He}{II} $\lambda1640$ emission has been identified in the halo of GN-z11 \citep{Maiolino2024b, Maiolino2026, Ubler2026}, suggesting a possible connection between UV-bright galaxy formation and Pop III assembly, as forecast by simulations \citep{Johnson2019, Venditti2023, Venditti2024, Venditti2026, Fisk2026}. Now, photometry can in principle aid in the identification of further \ion{He}{II}-emitting candidate systems. \citet{Nagao2008} discuss how Pop III-hosting galaxies can be identified through narrow-band imaging surveys targeting \ion{He}{II} $\lambda1640$. More recently, \citet{Trussler2023} suggest that Pop III candidates can be identified through the imprint of their characteristically strong \ion{He}{II} $\lambda 1640$ emission on NIRCam medium-band photometry. While photometric identifications of strong rest-frame optical lines (\Ha\ and \OIII) are routine \citep[e.g.\@][]{Trussler2023b, Trussler2026a, Trussler2026b}, already established in the Spitzer era through prominent photometric boosts in the 3.6 and 4.5 \textmu m filters \citep[the `IRAC excess',][]{Smit2014, Smit2015, Roberts-Borsani2016, Roberts-Borsani2020}, the reliable identification of UV line boosts in NIRCam photometry has yet to be achieved, due to their far subtler photometric imprint stemming from much lower line equivalent widths. Beyond \ion{He}{II} $\lambda1640$, recognising the presence of \CIV\ and/or \NIV\ boosting in photometry would efficiently guide us toward strong UV line-emitters, revealing hard radiation fields powered by massive star / AGN systems.

In this work, we conduct the first photometric search for strong UV line-emitters, identified at $z > 9$ through photometric boosts in deep medium-band photometry from JADES Data Release 5 \citep{Carreira2026, Hainline2026, Johnson2026, Robertson2026, Wu2026} in the GOODS-S and GOODS-N fields. We develop nebular-dominated \citep{Cameron2024, Katz2025, Trussler2026a} SED models, consisting of stellar continuum and corresponding nebular continuum and line emission, identifying 3 UV line-emitter candidates out of the parent sample of 224 galaxies at $z > 9$. We discuss the high incidence fraction of strong UV line-emission amongst compact, UV-bright galaxies with high medium-band SNR. Furthermore, we compare the extreme \CIV\ equivalent widths inferred for our photometric sample against photoionisation models and the latest spectroscopic observations. We further discuss the prospects for identifying Pop III candidates through \ion{He}{II} $\lambda 1640$ line boosting in NIRCam medium bands. 

This article is structured as follows. In Section~\ref{sec:data} we describe the data used in our analysis. In Section~\ref{sec:selection} we outline our SED-modeling procedure for selecting UV line-emitter candidates. In Section~\ref{sec:properties} we discuss the properties of our UV line-emitter candidates. In Section~\ref{sec:PopIII} we discuss the prospects for identifying Pop III candidates through the \ion{He}{II} $\lambda1640$ photometric excess in NIRCam medium-band photometry. Finally, we conclude in Section~\ref{sec:conclusions}. We adopt the AB magnitude system \citep{Oke1983}, and assume a flat $\Lambda$CDM cosmology with $\Omega _\mathrm{m}$ = 0.3 and $H_0 = 70~\mathrm{km}~\mathrm{s}^{-1}~\mathrm{Mpc}^{-1}$.

\section{Data} \label{sec:data}

We utilise the imaging \citep{Johnson2026}, photometry \citep{Robertson2026}, photometric redshift \citep{Hainline2026}, and morphological \citep{Carreira2026} data products in the GOODS-S (Great Observatories Origins Deep Survey South) and GOODS-N (North) fields \citep{Giavalisco2004} from JADES Data Release 5. The JADES fields benefit from substantial medium-band imaging, with the F162M, F182M, F210M, F250M filters being of particular importance to this study, tracing rest-frame UV line emission at $z > 9$ through photometric boosts in the photometry, as well as providing further UV continuum constraints. The majority of the medium-band imaging depth, area and filter coverage in the JADES fields comes from JADES-related programs, namely the JADES GTO \citep{Bunker2020, Bunker2023, Rieke2020, Rieke2023, Hainline2024, DEugenio2025, Eisenstein2026}, the JADES Origins Field \citep[JOF,][]{Eisenstein2025, DEugenio2026}, JEMS \citep[JWST Extragalactic Medium-band Survey,][]{Williams2023} and OASIS \citep[Observing All phases of StochastIc Star formation,][]{Looser2026a, Looser2026b}. Additionally, there is also extensive imaging from FRESCO \citep[First Reionization Epoch Spectroscopically Complete Observations,][]{Oesch2023}, as well as contributions from PANORAMIC \citep[Parallel wide-Area NIRCam Observations to Reveal And Measure the Invisible Cosmos,][]{Williams2025}, BEACON \citep[Bias-free Extragalactic Analysis for Cosmic Origins with NIRCam,][]{Morishita2025b}, and SAPPHIRES \citep[Slitless Areal Pure-Parallel HIgh-Redshift Emission Survey,][]{Sun2025}. We further use NIRCam wide-band imaging (F070W, F090W, F115W, F150W, F200W, F277W, F356W, F444W), as well as HST/ACS imaging in F435W, F606W, F775W, F814W, F850LP \citep{Giavalisco2004, Beckwith2006, Grogin2011, Koekemoer2011, Ellis2013b, Whitaker2019} in our analysis.

We adopt the smallest circular aperture photometry available, corresponding to $D=0.2$~arcsec diameter apertures \citep[`CIRC1' in the DR5 catalog,][]{Robertson2026}, thus maximising the possible SNR, which, as we shall demonstrate, is key for identifying the subtle imprint of UV emission lines on photometric data. Photometry is corrected for Galactic dust extinction using the \citet{Schlafly2011} $\mathrm{E(B-V)}$ dust map, adopting the \citet{Fitzpatrick1999} dust attenuation law with total-to-selective extinction ratio $R_\mathrm{V}=3.1$. We convert the absolute UV magnitudes $M_\mathrm{UV}$ inferred from our SED-fitting procedure (evauluated at 1500~\AA\ rest-frame) to `total' by scaling by the flux density ratio between the Kron aperture photometry and $D=0.2$~arcsec circular aperture photometry in the first wide-band fully redward of \Lya. In all SED-fitting, we impose a minimum flux density error of 5~per~cent in each filter, reflecting potential uncertainty in the flux calibration. 

We use the JADES DR5 catalog of $z > 8$ sources from \citet{Hainline2026}. Briefly, the JADES photometric catalog is fit using \textsc{eazy} with the \citet{Hainline2024} template set, consisting of the original \textsc{eazy} templates plus seven additional templates that were created to better span the observed colour space of galaxies in the JAGUAR simulations \citep{Williams2018}. $z > 8$ candidates are selected by requiring the following: i) the best-fit redshift exceeds 8; ii) the SNR in at least two photometric bands exceeds 5; iii) the difference in $\chi^2$ between the overall best-fit solution and the optimal solution at $z < 7$ exceeds 4. 

As we shall discuss, high SNR medium-band photometry is essential to reliably identify UV line-emitter candidates. Thus we restrict our analysis to sources where at least one of the [F162M, F182M, F210M] filters is available, and the SNR in all wide-band filters fully redward of \Lya\ exceeds 7. We further limit our analysis to sources at $z > 9$, as this is where \CIV\ is redshifted into the F162M filter. Finally, we limit our analysis to $z < 14.5$, the current redshift frontier \citep{Carniani2024, Carniani2025, Carniani2026, Naidu2026}. Applying these cuts, our $z > 9$ sample constitutes 224 galaxies with photometric redshifts across GOODS-S and GOODS-N. 

\section{UV line-emitter selection} \label{sec:selection}

\subsection{Nebular-dominated SED modeling}

We seek to identify the imprint of strong UV lines on medium- and wide-band photometry. These UV lines are associated with highly ionised species (e.g.\@ \ion{C}{IV}, \ion{N}{IV}, \ion{He}{II}) that demand energetic ionising photons, and are emitted at short UV wavelengths with high collision energies so naturally benefit from higher \ion{H}{II} region temperatures, thus likely driven by hard radiation fields powered by massive stars / AGN. These same ionising conditions therefore also result in relatively strong nebular continuum emission. Moreover, our photometric selection will naturally be biased towards the most extreme, high equivalent width emitters where the photometric boost signal is the strongest, further favouring strong nebular emission. Ultimately, we wish to identify Pop III candidates through their characteristically strong \ion{He}{II} emission, and these Pop III systems are `nebular-dominated' \citep{Cameron2024, Katz2025, Trussler2026a}, with a nebular continuum at non-ionising wavelengths that is brighter than the stellar continuum that is powering it (through ionising photons). Hence we model the spectra of our UV line-emitters as a combination of the continuum emission from an ionising source and the resulting nebular continuum and line emission.

We determine the nebular emission using temperature-dependent emissivities from PyNeb \citep{Luridiana2015}. We generate pre-computed emissivity lookup tables to speed up ($> 100\times$) the model generation during the nested sampling fitting procedure. We note that our nebular-dominated modeling is very flexible, and should in principle be able to fit a wide diversity of spectral shapes, especially given the limited number of NIRCam detection bands as one pushes to increasingly higher redshifts (e.g.\@ F200W, F277W, F356W, F444W for wide bands at $z = 10$). In contrast, conventional photoionisation modeling, while more physically-motivated and self-consistent, is more rigid, with the resulting spectra depending on the grid of gas conditions adopted (e.g.\@ ionisation parameter $U$, gas-phase metallicity $Z_\mathrm{gas}$, gas density $n$, and abundance pattern C/O), the \ion{H}{II} region geometry, as well as the assumptions made about the shape of the ionising continuum of the photoionisation source.

\subsubsection{Continuum emission}

\begin{figure*}
\centering
\includegraphics[width=.8\linewidth]{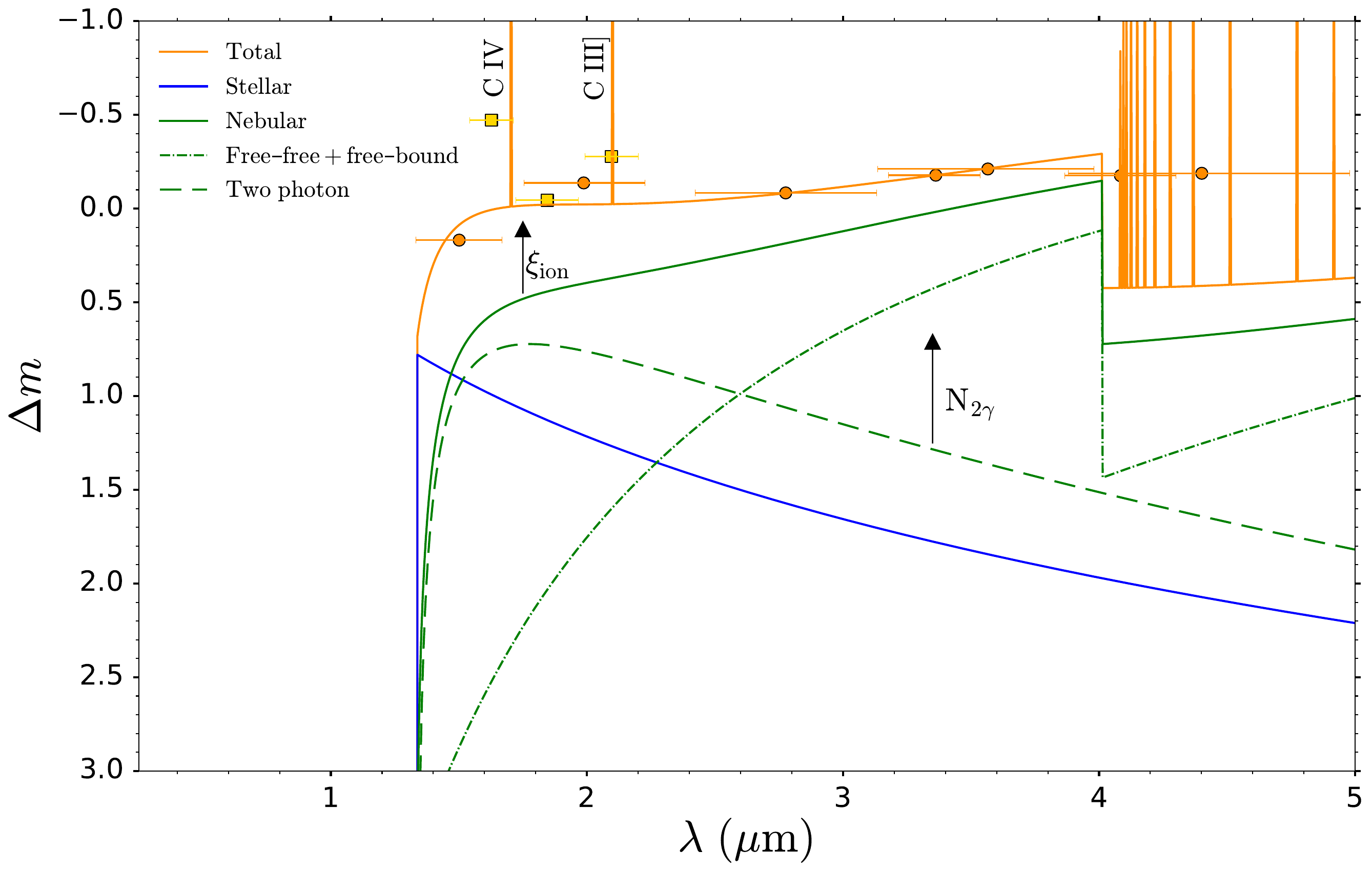}
\caption{The nebular-dominated SED model (total emission, orange) used to identify UV line-emitting candidates. Starting from the power-law continuum emission from the ionising source (assuming fixed $\beta = -3$, so consistent with young stellar populations; blue), the normalisation of the nebular continuum emission (solid green, given by the sum of the free--free, free--bound and two-photon emission) is freely varied during the fitting process, corresponding to a range of possible ionising photon production efficiencies $\xi_\mathrm{ion}$, thus flexibly tracing different possible IMFs. We further allow for possible enhancement/suppression of the two-photon continuum emission (green dashed) through the two-photon enhancement factor $N_{2\gamma}$, attributable to collisional excitation in hot gas, and collisional de-excitation in dense gas, respectively, resulting in a large diversity in possible nebular continuum spectral shapes. The \ion{H}{II} region temperature $T$ controls the shape of the free--free and free--bound emission (green dot-dashed). Hydrogen emission lines in the rest-frame optical are included assuming case B, with simple prescriptions for \ion{He}{I} $\lambda 3889$ and $\lambda 4471$ emission. \OIII\ emission is controlled through the doubly-ionised oxygen abundance $12 + \log(\mathrm{O^{++}/H)}$, adopting fixed line ratios with \OII\ $\lambda\lambda3726, 3729$ and \NeIII\ $\lambda\lambda3869, 3967$. Finally, we identify UV line-emitter candidates through the photometric excess caused by the UV lines (nominally \CIV\ $\lambda\lambda1548,1550$, \ion{O}{III}] $\lambda\lambda1661,1666$ and \CIII\ $\lambda\lambda1907,1909$) in NIRCam medium-band filters, here showing F162M, F182M, F210M (yellow squares) for a galaxy at $z=10$.}
\label{fig:ndg_components}
\end{figure*}

Our spectral model is constructed as follows, with various components shown in Fig.~\ref{fig:ndg_components}, building on the nebular-dominated modeling framework discussed in \citet{Cameron2024} and \citet{Katz2025}. We begin with the ionising source (shown in blue), whose non-ionising continuum is assumed to follow a power law, with $f_{\lambda, *} = A_{1500}(\lambda/\lambda_{1500})^\beta$, where $A_{1500}$ is the amplitude, $\lambda_{1500} = 1500$~\AA, and $\beta$ is the UV slope. For simplicity, and to reduce the number of free parameters in the model, we fix $\beta = -3$, therefore akin to the UV slope expected for a young stellar population (with a redder slope $\beta > -3$ for the combined stellar+nebular continuum emission). We note that AGN accretion disks can have redder UV slopes than this \citep{Nakajima2018, Nakajima2022}, but in the case of nebular-dominated emission, this continuum component will likely be subdominant compared to the bright nebular continuum, so should not have a substantial effect on the fit. Indeed, if we instead adopt $\beta = -1.5$, roughly the UV--optical power-law index seen in composite quasar spectra \citep{VandenBerk2001}, then following the selection procedure (outlined in the following sections), we obtain the same 3 UV line-emitter candidates as with the nominal $\beta = -3$ stellar continuum model.

While young ($\lesssim3$~Myr) stellar populations generally have relatively similar UV slopes $\beta \approx -3$ \citep{Cullen2024, Austin2025}, they can dramatically differ in their ionising continua, with the ionising photon production rate $\dot{N}_\mathrm{ion}$ and the hardness of the ionising radiation generally increasing with increasing stellar temperature and/or an increasingly more top-heavy IMF \citep{Schaerer2002, Schaerer2003, Raiter2010, Zackrisson2011}. Thus the resulting nebular continuum and line emission from photoionisation modeling can sensitively depend on the ionising continuum assumed, as this affects both the normalisation and spectral shape of the continuum, together with the strengths of the various emission lines considered. Rather than directly specify the ionising continuum, we instead parameterise the normalisation of the nebular continuum and its spectral shape, together with the volume-averaged abundances of various metal species, thus implicitly encoding information about the ionising spectrum, though not necessarily in a fully self-consistent way. 

The normalisation of the nebular continuum (shown in solid green) is governed by the ionising photon production efficiency $\xi_\mathrm{ion} = \dot{N}_\mathrm{ion}/L_{\nu,1500}$, which specifies how bright the nebular continuum is relative to the stellar continuum, through the ratio between the ionising photon production rate and the monochromatic luminosity density of the stellar continuum at 1500~\AA\ $L_{\nu,1500}$. The greater $\xi_\mathrm{ion}$, the more recombination emission per unit stellar continuum emission, and so the more the nebular continuum begins to dominate. For young starbursts following a Kroupa IMF, $\log\, (\xi_\mathrm{ion} /\mathrm{(Hz\ erg^{-1})}) \approx 25.85$, and the stellar continuum typically dominates blueward of ${\sim}3000$~\AA\ \citep{Trussler2026a}. On the other hand, for Pop III systems, the ionising photon production efficiency (for typical Pop III star mass $M_\mathrm{*} \approx 100~\mathrm{M}_\odot$) can be as high as $\log\, (\xi_\mathrm{ion} /\mathrm{(Hz\ erg^{-1})}) \approx 26.70$ \citep{Zackrisson2011}, and the nebular continuum dominates at all non-ionising wavelengths \citep{Trussler2026a}. For reference, in Fig.~\ref{fig:ndg_components}, we assume $\log\, (\xi_\mathrm{ion} /\mathrm{(Hz\ erg^{-1})}) = 26.50$, approximately corresponding to the ionising photon production efficiencies seen for the Pop III.2 (with typical Pop III star mass $M_\mathrm{*} \approx 10~\mathrm{M}_\odot$) models of \citet{Zackrisson2011}. Now, assuming no escape of ionising photons, the photoionisation rate equals the recombination rate, with $\dot{N}_\mathrm{ion} = R_\mathrm{recomb} = n_\mathrm{e}n_\mathrm{p}\alpha_{B}(T)V$, where $\alpha_{B}(T)$ is the case-B recombination rate coefficient, $T$ is the \ion{H}{II} region temperature, and $V$ is the \ion{H}{II} region volume. Note that allowing for ionising photon escape \citep[where escape fractions approaching unity are possible for these high-redshift, primordial systems][]{Marques-Chaves2026, Curti2026} would just serve to reduce the effective photoionisation rate, akin to lowering $\xi_\mathrm{ion}$. Given hydrogen emissivity $\epsilon(T)$, the resulting nebular emission is given by $L = n_\mathrm{e}n_\mathrm{p}\epsilon(T)V = [\epsilon(T)/\alpha_B(T)] \cdot \dot{N}_\mathrm{ion}$, i.e.\@ proportional to $\xi_\mathrm{ion}$. 

This nebular continuum emission has three distinct components. Firstly, the free--free emission (also known as bremsstrahlung), which follows an exponential profile with $f_\nu \propto e^{-hc/\lambda kT}$ \citep{Brown1970, Ercolano2006, Osterbrock2006, Draine2011}. Secondly, the free--bound emission, which follows that same exponential profile, but is also marked by discontinuities, with direct recombinations to $n=2$ causing the Balmer jump at 3646~\AA\ (and additional jumps associated with higher $n$). We combine the free--free and free--bound emission together, displayed as the green dot-dashed curve in Fig.~\ref{fig:ndg_components}. As discussed in \citet{Trussler2026a}, due to the exponential profile, the free emission $f_\nu$ is always rising (apart from at the discontinuities) with increasing wavelength, follows a steeper decline at lower temperatures, and gradually flattens at longer wavelengths due to the $1/\lambda$ behaviour. Lastly, the two-photon continuum (dashed green) also contributes to the nebular emission, corresponding to downward transitions from the 2s to 1s state, achieved through the emission of two photons (rather than one, namely \Lya, which is forbidden), whose total energy sums to that of \Lya, resulting in a continuum of photon--photon energy pairs following a fixed spectral shape.

Importantly, while the free--free, free--bound emission and two-photon continuum emission arise due to collisional processes (recombination for the latter two) involving ionised hydrogen, two-photon continuum emission can also be generated through the collisional excitation of neutral hydrogen to the $n=2$ state \citep{Raiter2010, Mas-Ribas2016, Katz2025, Schaerer2025, Trussler2026a}. Provided that the \ion{H}{II} region temperatures are sufficiently high to overcome the energy barrier and/or there is a non-negligible neutral fraction of hydrogen, this collisionally-enhanced two-photon continuum emission can be substantial, possibly reaching up to ${\sim}3\textrm{--}4\times$ the brightness of the recombination-only scenario. On the other hand, at sufficiently high densities, approaching or exceeding the critical density \citep[$\sim 10^4$~cm$^{-3}$,][]{Draine2011} of the 2s state, the two-photon continuum emission can be suppressed by $l$-changing collisions to the 2p state, resulting in enhanced \Lya\ emission \citep{Cameron2024, Katz2025, Schaerer2025, Trussler2026a}. Thus collisional (de-)excitation can lead to a decoupling between the two-photon and free--free + free--bound emission, resulting in a great diversity in possible nebular continuum shapes, depending on both the \ion{H}{II} region temperature, but also on the strength of the two-photon continuum emission. We parameterise the enhancement/suppression of the two-photon emission through $N_{2\gamma}$, the two-photon enhancement factor, with the resulting two-photon emission given by $f_{2\gamma}(\lambda) = N_{2\gamma} \times f_{2\gamma, \mathrm{recomb}}(\lambda)$, i.e.\@ $N_{2\gamma}$ is the multiplicative boost over the recombination-only scenario. Hence $N_{2\gamma} = 0.5, 1, 2$ corresponds to suppression, the nominal scenario, and enhancement of the two-photon continuum emission, respectively.

\subsubsection{Line emission}

Having specified the implementation of the continuum components, we now turn to the line emission. While our analysis focuses on the rest-frame UV lines, accounting for the rest-frame optical emission lines also matters, as their collective emission will have a non-negligible effect on both medium- and wide-band photometry, raising the bandpass-averaged flux density well above the continuum level. 

We assume that the hydrogen line emission follows case B, including the Balmer series from \Ha\ down to H15 (i.e.\@ the $n=15\to2$ transition). We note that \Ha\ emission can be collisionally enhanced above the case-B rate in Pop III systems \citep{Raiter2010}, though it falls outside of our NIRCam spectral range at the redshifts considered. Still, such case-B departures could be accounted for in future work through introduction of a scaling parameter, or a more physically-motivated framework for describing the line emission. We further include \ion{He}{I} $\lambda 3889$ and $\lambda 4471$ emission, excluding $\lambda 5876$ as it falls outside our spectral range. For simplicity, we assume fixed line ratios with respect to \Ha, motivated by the ratios seen in \textsc{bagpipes} \citep{Carnall2018} \textsc{cloudy} models \citep{Ferland2017, Gunasekera2025} with gas density $n=100$~cm$^{-3}$. Still, we acknowledge that the line ratios will depend on temperature and gas density, as well as the size of the He$^+$ zone, but ignore this effect as the helium emission lines are relatively weak, and we wish to keep our model as simple as possible. 

We further include rest-frame optical metal lines. The strength of the \OIII\ $\lambda 5007$ emission is given by $L = n_\mathrm{e}n_\mathrm{O^{++}}\epsilon_{\lambda 5007}(T)V_\mathrm{O^{++}} = \left(n_\mathrm{O^{++}}/n_\mathrm{H}\right)_\mathrm{V}[\epsilon_{\lambda 5007}(T)/\alpha_B(T)]\cdot\dot{N}_\mathrm{ion}$, where $V_\mathrm{O^{++}}$ is the volume of the O$^{++}$ region (possibly a subset of the \ion{H}{II} region), and $\left(n_\mathrm{O^{++}}/n_\mathrm{H}\right)_\mathrm{V}$ is the volume-averaged doubly-ionised oxygen abundance. We parameterise the amount of oxygen through $12 + \log(\mathrm{O^{++}/H})$. The strengths of the \OIII\ $\lambda4959$ and $\lambda4363$ lines are determined accordingly, and we assume a low-density scenario, where the \OIII\ lines are not affected by collisional effects. We also include \OII\ $\lambda\lambda 3726, 3729$ emission and \NeIII\ $\lambda\lambda3869, 3967$ emission. For simplicity, we assume fixed line ratios with respect to \OIII\ $\lambda5007$, motivated by ratios seen in \textsc{bagpipes} \textsc{cloudy} models \citep{Ferland2017, Gunasekera2025} at $\log U \approx -2$, again to reduce the number of free parameters in the model.

The combination of the stellar continuum emission, the nebular continuum emission, and the rest-frame optical line emission constitutes our base model. In order to identify strong UV line-emitter candidates, we also consider UV-line models that include some rest-frame ultraviolet emission lines. Firstly, we build on the base model by also incorporating \OIII\ $\lambda\lambda 1661, 1666$ emission, using the same parameterisation as above. Secondly, we consider the need for carbon- or nitrogen-based emission lines, corresponding to the carbon and nitrogen models, respectively. For carbon, we include \CIII\ $\lambda\lambda1907, 1909$ emission and \CIV\ $\lambda\lambda1548, 1550$ emission. For nitrogen, we instead include the \NIII\ quintuplet around 1750~\AA, and \NIV\ $\lambda\lambda 1483, 1486$ emission. The parameterisation is the same in either case. For example, in the case of carbon, the volume-averaged carbon abundance is given by $12 + \log(\mathrm{C/H})$, with a fraction $f_\mathrm{C^{++}}$ in the doubly-ionised state, and the remaining fraction ($1 - f_\mathrm{C^{++}}$) assumed to be in the triply-ionised state. We do not consider models that include both carbon and nitrogen emission, as it is challenging to accurately disentangle the contributions from different species to the perceived photometric boost signal, this requiring follow-up spectroscopy to separate the individual lines providing the collective signal. We simply wish to identify systems where such UV line boosting is likely present, attributing this to either carbon/nitrogen and oxygen, in an effort to reduce the number of free parameters in the modeling procedure. 

Finally, damped \Lya\ absorption can contribute to the flux density deficit seen in dropout filter photometry, causing photometric redshifts to be overestimated unless accounted for \citep{ArrabalHaro2023, Fujimoto2023, Finkelstein2024, Hainline2024, Heintz2024, Heintz2025, Heintz2026, Asada2025, Witten2025, Witstok2026}. Indeed, this effect can be particularly strong at the redshifts we are considering, causing a potential mismatch between the redshift implied by the dropout signal and the redshift implied by the UV line boost in medium-band photometry. Hence we also consider a base model and carbon model with DLA absorption included in our fitting procedure, adopting the \Lya\ cross-section and DLA parameterisation of \citet{Totani2006}.

\subsubsection{Nested sampling}

We fit the photometry of our high-redshift sample with these models, using the dynesty \citep{Speagle2020} nested sampling algorithm \citep{Skilling2004, Skilling2006, Feroz2009}, yielding posteriors on the model parameters. We adopt $N_\mathrm{live} = 1000$ live points. Before fitting, we renormalise the photometry of each source, by dividing by the median flux density in the filters with $\mathrm{SNR} > 3$ for that source, resulting in flux density values $\sim 1$. We assume the following uniform priors on the model parameters:

\begin{itemize}
    \item $A_\mathrm{1500} \in [0, 10]$ for the amplitude of the stellar continuum power-law emission, with fixed $\beta = -3$.
    \item $\log\, (\xi_\mathrm{ion}/(\mathrm{Hz\ erg^{-1}})) \in [24.5, 27.0]$ for the ionising photon production efficiency for the base (DLA) model, demanding higher $\log\, (\xi_\mathrm{ion}/(\mathrm{Hz\ erg^{-1}})) \in [25.5, 27.0]$ for the UV line-emitter models.
    \item $N_{2\gamma}\in [0, 5]$ for the two-photon enhancement factor.
    \item $T \in [10000, 30000]$~K for the \ion{H}{II} region temperature.
    \item $12 + \log(\mathrm{O^{++}/H}) \in [6, 8]$ for the volume-averaged doubly-ionised oxygen abundance.
    \item $12 + \log(\mathrm{C/H}) \in [5, 8]$ for the volume-averaged carbon (or nitrogen) abundance.
    \item $f_\mathrm{C^{++}} \in [0, 1]$ for the fraction of carbon (or nitrogen) in the doubly-ionised state. 
    \item $\log_{10}(N_\mathrm{HI}/\mathrm{cm}^{-2}) \in [19, 23]$ for the neutral hydrogen column density in the DLA models. 
    \item $z \in [z_\mathrm{EAZY} - 0.15(1+z_\mathrm{EAZY}), z_\mathrm{EAZY} + 0.15(1+z_\mathrm{EAZY})]$ for the photometric redshift. 
\end{itemize}

\subsection{EAZY and Bagpipes fitting}

We wish to concretely establish the presence of strong UV line boosting for our UV line-emitter candidates. Hence we further fit the photometry of our high-redshift galaxy sample with conventional models, as these could potentially result in a better quality of fit for some sources, especially if the nebular-dominated base model does not provide an adequate description of the data. 

We consider two complementary spectral-fitting procedures. Firstly, we adopt a template-fitting approach with \textsc{eazy} \citep{Brammer2008}, utilising two different template sets. We fit the photometry with the \citet{Hainline2024} templates, consisting of the original \textsc{eazy} templates plus seven additional templates that were created to better span the observed colour space of galaxies in the JAGUAR simulations. We also fit the photometry with the \citet{Larson2023} template set, which uses the twelve \textsc{eazy} ``tweak\_FSPS'' templates together with six supplementary templates that exhibit bluer rest-frame UV colours. 

Secondly, we fit the photometry with \textsc{bagpipes} \citep{Carnall2018}. We utilise the v2.2 BPASS stellar templates \citep{Stanway2018} with a $300~\mathrm{M}_\odot$ upper mass threshold. We use a non-parametric star-formation history, adopting the \citet{Leja2019} continuity model with [0, 3, 10, 30, 100, $a_\mathrm{max}$]~Myr age bins, where $a_\mathrm{max} = \min(t_\mathrm{Univ}(z_\mathrm{EAZY}) - t_\mathrm{Univ}(z=20),\ 300)$. We assume a bursty-continuity prior \citep{Tacchella2022}, following a Student's t-distribution with $\sigma = 1.0$ and $\nu = 2$. We adopt the following uniform priors on fitting parameters. 

\begin{itemize}
\item $\log_{10} (M_*/\mathrm{M}_\odot) \in [3, 13]$ for the stellar mass formed.
\item $Z/\mathrm{Z}_\odot \in [0.0005, 1]$ for the metallicity, which we assume is the same for the stars and gas.
\item $\log_{10} U \in [-4, 0]$ for the ionisation parameter.
\item $A_\mathrm{V} \in [0, 5]$ for the dust attenuation, assuming the \citet{Calzetti2000} dust attenuation law, with greater extinction in < 10~Myr old \ion{H}{II} regions than outside, with $\mathrm{E(B-V)}_\mathrm{out} = 0.44 \times \mathrm{E(B-V)}_\mathrm{in}$.
\item $z \in [0, 15]$ for the redshift.
\end{itemize}

Importantly, for both the \textsc{eazy} and \textsc{bagpipes} fitting, we set all UV line fluxes in the templates and models to zero. If our UV line-emitter models provide a much better fit to the data, then this further establishes the need for including such lines to describe the photometry of our UV line-emitter candidates.

\subsection{The need for medium bands}

\begin{figure}
\centering
\includegraphics[width=\linewidth]{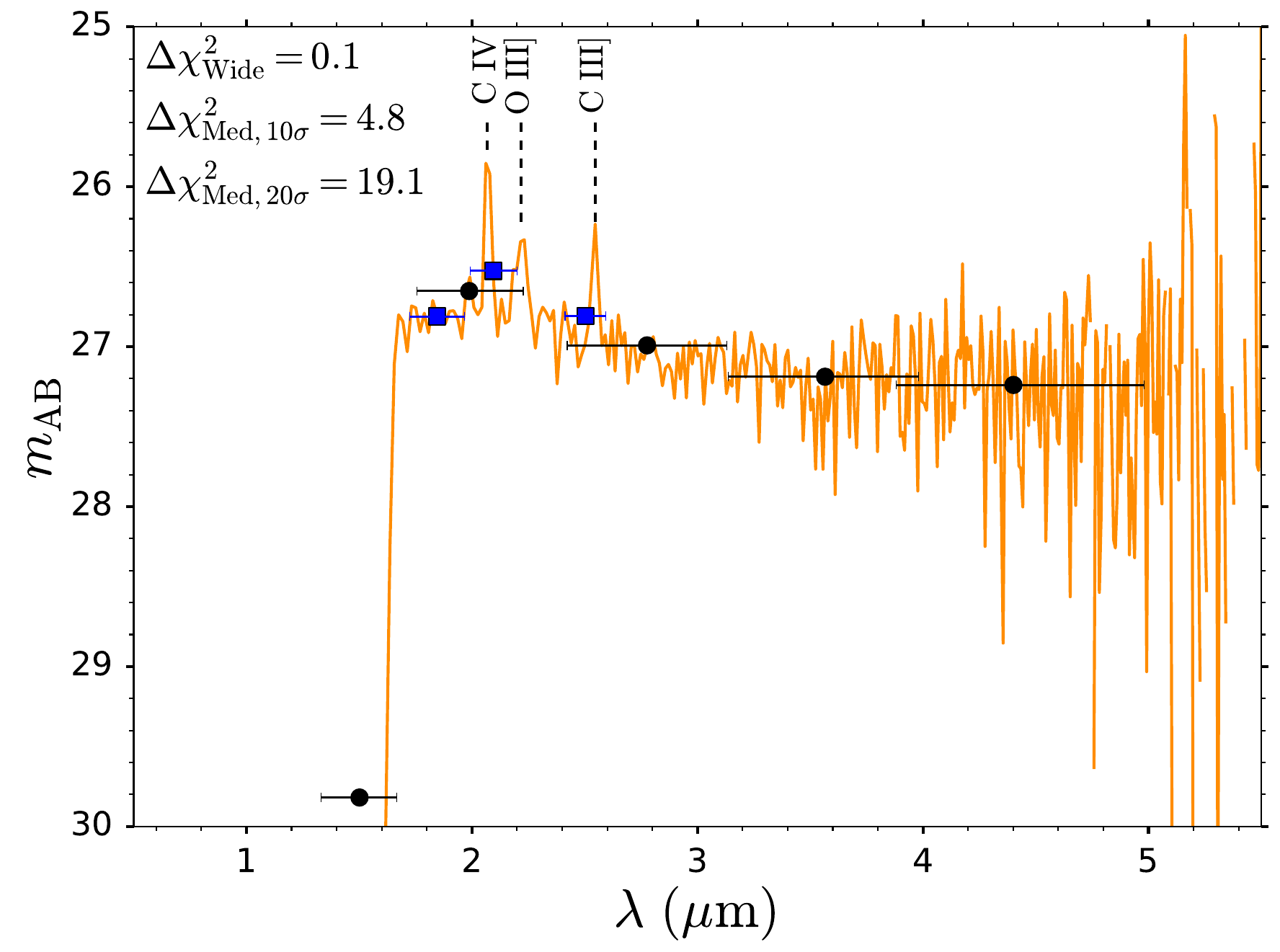}
\caption{NIRSpec PRISM spectrum (orange) of GHZ2, a UV-bright galaxy at $z=12.34$ with strong \CIV, \ion{O}{III}] and \CIII\ emission, also showing synthetic NIRCam wide-band (black circles) and medium-band (blue squares) photometry in the F182M, F210M, F250M filters. Using only wide-band photometry, there is no clear photometric evidence for the presence of strong UV lines, with only $\Delta \chi^2_\mathrm{Wide} = 0.1$ between models including/excluding UV lines. Thus high signal-to-noise medium-band photometry is crucial to reliably identify the minor photometric boost by strong UV lines, resulting in $\Delta \chi^2_\mathrm{Med,\ 10\sigma} = 4.8$ and $\Delta \chi^2_\mathrm{Med,\ 20\sigma} = 19.1$ for photometry with $\mathrm{SNR} = 10,\ 20$, respectively.}
\label{fig:GHZ2}
\end{figure}

Here we further motivate the need for medium-band photometry to reliably infer the presence of strong rest-frame UV emission lines. We show the NIRSpec/PRISM spectrum of GHZ2 in Fig.~\ref{fig:GHZ2}, retrieved from the Dawn JWST Archive \citep{deGraaff2024, Heintz2024}. A bright galaxy at $z=12.34$ \citep{Castellano2024, Castellano2026}, the strong \CIV, \ion{O}{III}], \CIII\ lines are clearly present in the spectrum. We show synthetic wide-band photometry (in the F150W, F200W, F277W, F356W, F444W filters) constructed from this spectrum as black circles, with synthetic medium-band photometry (in the F182M, F210M, F250M filters) shown as blue squares. Given knowledge of the spectrum, a minor photometric excess attributable to \CIV\ and \ion{O}{III}] line boosting is evident in F200W, with a much stronger excess in the narrower F210M medium-band filter, and a small excess due to \CIII\ in F250M.

Now we briefly test our ability to identify the UV line boosting, comparing the quality-of-fit between fitting the photometry with the base model with no UV lines, and the UV line-emitter model including the \CIV, \ion{O}{III}] and \CIII\ lines. Here we simply consider the minimum $\chi^2$ achieved using the \textsc{lmfit} \citep{Newville2016} $\chi^2$-minimisation procedure, adopting the synthetic photometry as is (i.e.\@ not perturbed by noise), and trialing different SNR regimes and filter configurations. Using only the wide-band photometry (which is currently all that is available for this source), which has SNR=20 in all the detection bands, there is no clear evidence for the need to consider UV emission lines, with only $\Delta\chi^2_\mathrm{Wide} = \chi^2_\mathrm{Base} - \chi^2_\mathrm{UV\ line} = 0.1$ between the base model and UV line model. Here the slight F200W excess can simply be reproduced in the continuum-only model through a blue UV slope.

Despite GHZ2 being considered a strong UV line-emitter, photometric evidence supporting such strong emission is subtle, especially in wide-band photometry. This is in contrast to the rest-frame optical emission lines, whose boosts can be readily recognised in wide bands \citep[e.g.\@][]{Trussler2026a, Trussler2026b}. The difference in inference stems from the much lower equivalent widths of rest-frame UV lines. Indeed, while the UV line equivalent widths of GHZ2 may be considered to be high with respect to other galaxies and model expectations, the equivalent widths are still low in an absolute sense ($\sim 10\textrm{--}100$~\AA), especially compared to that seen for e.g.\@ \Ha\ and \OIII\ $\lambda5007$ (${\sim}1000\textrm{--}4000$~\AA) in strong line-emitter galaxies \citep[whose incidence rate increases with redshift,][]{Boyett2024}. The low UV equivalent widths are due to the relatively lower line fluxes in the UV compared to the optical, combined with the much higher $f_\lambda$ continuum. For example, assuming a flat $f_\nu$ spectrum, the $f_\lambda$ continuum is ${\sim}10\times$ higher at the \CIV\ wavelength than at \OIII\ $\lambda5007$. Moreover, these extreme starburst systems will also have a notable Balmer jump \citep{Cameron2024, Katz2025, Trussler2026a}, resulting in a higher $f_\nu$ in the rest-frame UV than in the optical. Still, when it comes to photometry, the UV lines benefit from being at shorter wavelengths, resulting in narrower filter widths $\Delta \lambda$ for a given filter spectral resolution $R$. Thus the resulting line boost to the bandpass-averaged flux density will be higher for a given equivalent width compared to in the rest-frame optical. This line boost, captured by the magnitude shift $\Delta m$, is approximately $\Delta m = -2.5\log_{10}(1 + \mathrm{EW_{rest}(1+z)/\Delta \lambda}) \approx -2.5\log_{10}(1 + \mathrm{EW_{rest}/(\lambda_\mathrm{line}/R)})$, where $\Delta \lambda = \lambda_\mathrm{filt}/R \approx \lambda_\mathrm{line}(1+z)/R$. For a typical wide-band filter, with $R \approx 4$, strong \CIV\ emission with $\mathrm{EW_{C\ IV}} = 50$~\AA\ will only result in a modest 12~\% boost to wide-band photometry.

Thus medium bands, with their narrow spectral range, are essential to reliably recognise the otherwise subtle boosts by strong UV lines, providing both a continuum probe and a more sensitive response to any emission lines present. Assuming $R=10$, the $\mathrm{EW_{C\ IV}} = 50$~\AA\ emission line would result in a more noticeable (but still subtle) 30~\% boost to medium-band photometry. With SNR=10, this boost corresponds to a $3\sigma$ departure from the continuum, resulting in a $\Delta \chi^2 = 9$ deviation for a model forced to follow the continuum emission. In practice, fitting such continuum-only models to the data will result in lower $\Delta \chi^2$ than this, as the continuum parameters are adjusted to more closely match the discrepant line-boosted datapoint, compromising the fit quality elsewhere. 

We now further include the synthetic F182M, F210M, F250M photometry in the fitting procedure, which probe the UV continuum, \CIV, and \CIII, respectively. Adopting SNR=10 for all the medium and wide detection bands, we obtain tentative evidence for the presence of UV lines with $\Delta\chi^2_\mathrm{Med, 10\sigma} = 4.8$ between the models including and excluding carbon+oxygen UV lines. Hence even at moderate SNR and relatively strong UV lines, robust identification of UV line boosting is challenging. Pushing to SNR=20, the maximum typically allowed in SED-fitting procedures, we obtain robust evidence for the presence of UV lines, with $\Delta\chi^2_\mathrm{Med, 10\sigma} = 19.1$. Hence high SNR medium-band photometry, achieved through deep imaging on brighter targets is necessary to recognise the minor imprint of strong UV emission lines on photometric data, motivating our use of the deep JADES imaging with 0.2~arcsec diameter aperture photometry. 

\subsection{Mock selection tests}

As the photometric identification of UV line-emitting candidates typically hinges on an observed photometric boost in a single medium-band filter, the spurious identification of candidates driven by noise in the data (i.e.\@ false positives) is a concern. Thus we conduct mock selection tests to motivate our final selection criteria for identifying UV line-emitter candidates. 

For each galaxy in our high-redshift sample ($N = 224$), we utilise the posterior predictive median fit for the nebular-dominated base model (i.e.\@ without UV emission lines) to generate synthetic photometry in the filters available for that source. We then generate 5 realisations of mock observed photometry for that system, by perturbing the synthetic photometry in each band by a Gaussian with zero mean and standard deviation given by the noise measurement in the JADES DR5 photometric catalog \citep{Robertson2026}. This procedure thus results in 1120 sets of mock photometry. We fit this mock photometry following our nested sampling procedure, using both the base model and the carbon UV-line model. In principle, since the mock photometry was generated using the base model without UV emission lines, our fitting procedure should not find strong evidence for UV line boosts. In practice, due to noise, spurious line boosts may be identified, through an improvement in fit when using the carbon UV-line model, quantified through the difference in $\chi^2$ with the nebular-dominated base model via $\Delta \chi^2_\mathrm{NDG} = \chi^2_\mathrm{Base} - \chi^2_\mathrm{UV\ line}$. 

Out of the 1120 instances of mock photometry, we find that there are 12 mock sources where $\Delta \chi^2_\mathrm{NDG} > 4$. Thus such a low selection threshold is unsatisfactory, expected to result in 2.4 spurious (false positive) UV line-emitter candidates in our high-redshift sample of 224 galaxies. Indeed, adopting such a threshold (and further criteria we will discuss in the next section) we identify 3 UV line-emitter candidates with $\Delta \chi^2 \approx 4$, whose apparent photometric boosts are therefore likely to just be a result of noise in the data. If we instead utilise the stricter $\Delta \chi^2_\mathrm{NDG} > 9$ threshold, we only find 1 spurious source (with $\Delta \chi^2_\mathrm{NDG} = 9.8$), corresponding to an expected 0.2 false positive candidates in our high-redshift galaxy sample. Thus any candidates identified with this higher threshold (we in fact identify 3) are rather likely to be genuine, with the probability of [0, 1, 2, 3] false positives in our sample being [81.9, 16.4, 1.6, 0.1]\%. 

\subsection{UV line-emitter candidates}

\begin{figure}
\centering
\includegraphics[width=\linewidth]{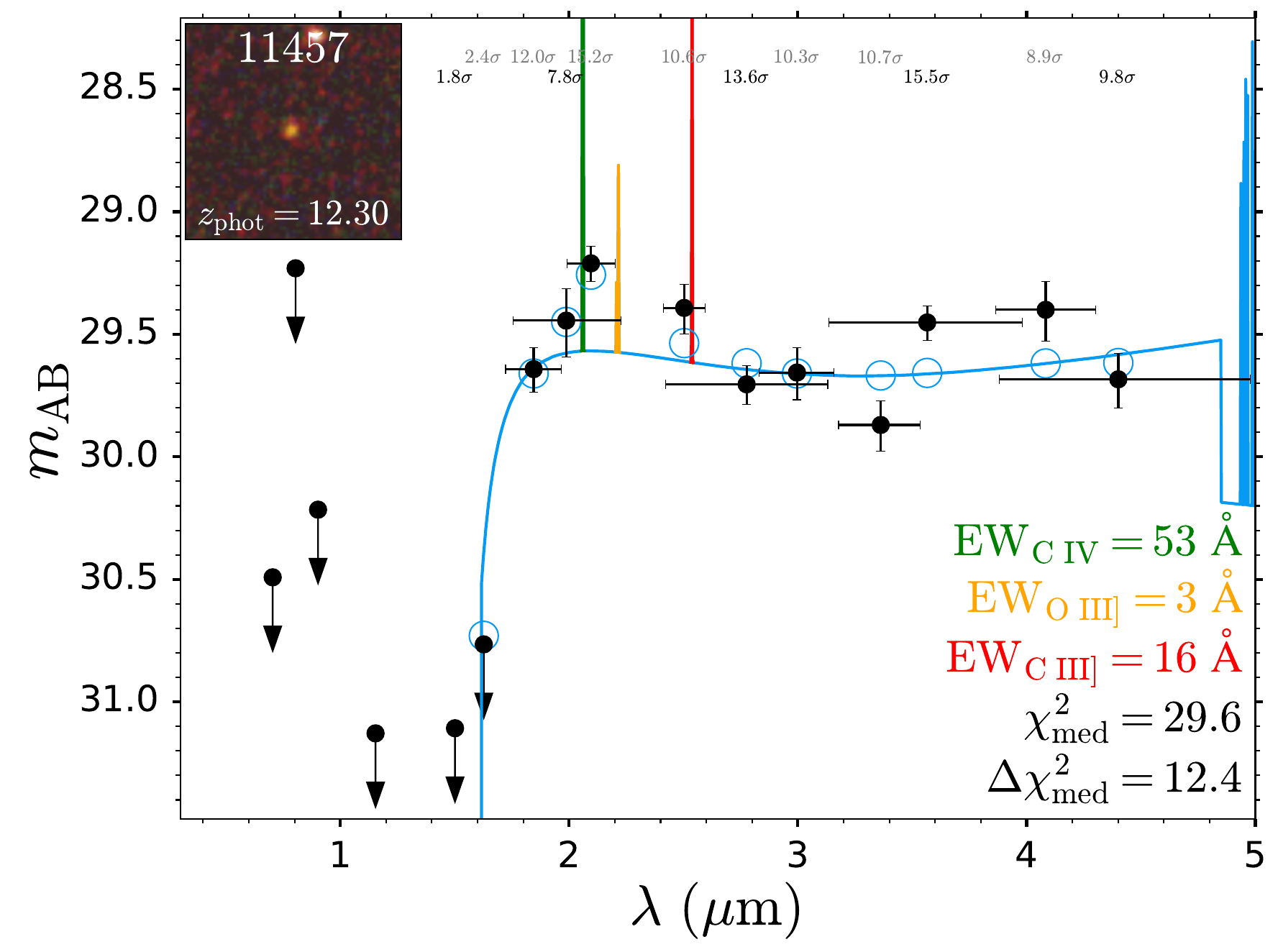} 
\includegraphics[width=\linewidth]{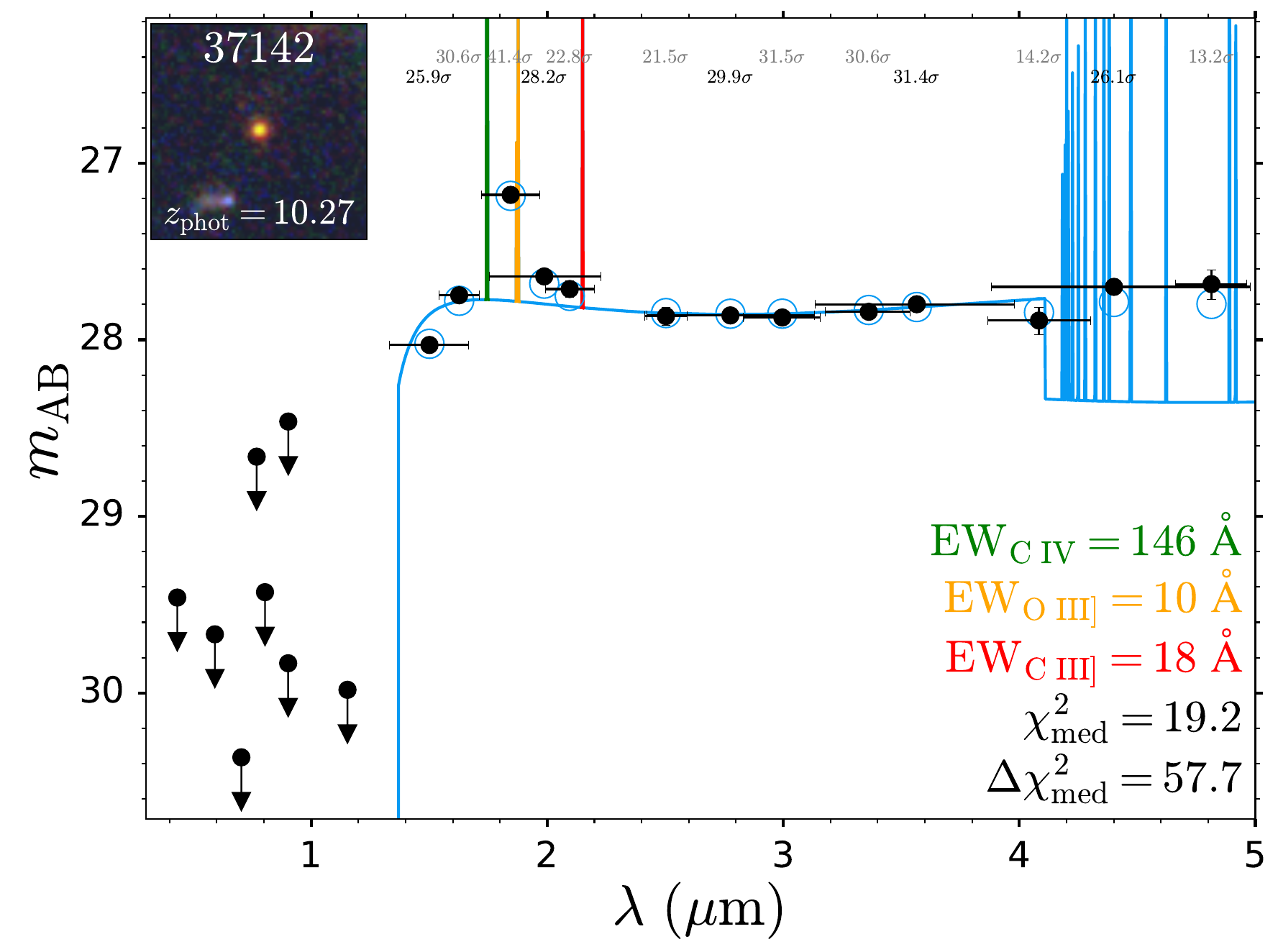} 
\includegraphics[width=\linewidth]{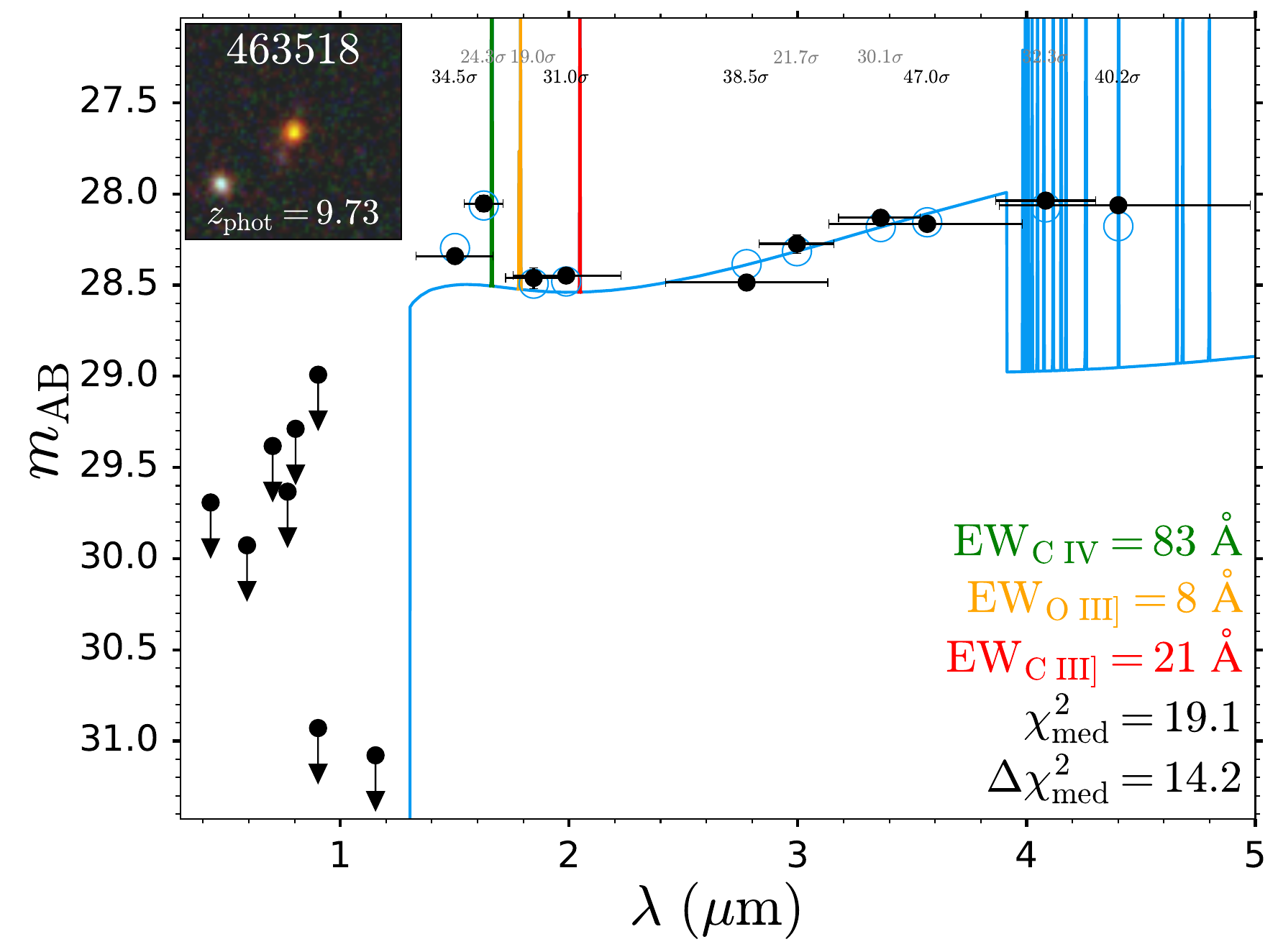} 
\caption{SEDs of our three UV line-emitter candidates. We show the observed photometry (black), as well as the posterior predictive median spectrum and associated bandpass-averaged flux densities (blue) for the carbon UV-line model including \CIV, \ion{O}{III}] and \CIII\ emission. Non-detections are shown as downward arrows at the $3\sigma$ upper limits, and the SNR in $D=0.2$~arcsec apertures for each filter are displayed. We highlight the positions of the \CIV\ (green), \ion{O}{III}] (orange) and \CIII\ (red) lines, also displaying the median inferred equivalent width values, and the median $\chi^2_\mathrm{med}$ and the improvement in fit $\Delta \chi^2_\mathrm{med}$ upon including the UV emission lines in the modeling procedure. We show a $2\times2$~arcsec RGB (F444W, F200W, F115W) cutout, also showing the JADES DR5 NIRCam ID and median inferred photometric redshift. We note the prominent photometric boosts for the candidates, tracing relatively high \CIV\ equivalent widths with $\mathrm{EW_{C\ IV}} \approx 50\textrm{--}150$~\AA.} 
\label{fig:candidates}
\end{figure}

Having established our SED-modeling procedure and the need for medium-band photometry, we now discuss our selection criteria for identifying UV line-emitting candidates. As discussed previously, we require the models including UV lines to provide a substantial improvement to the quality of fit compared to models without such lines, emphasizing the likely presence of strong UV line boosts in the photometry. Our main selection criterion compares the $\chi^2$ between the nebular-dominated models with and without UV lines, with $\Delta \chi^2_\mathrm{NDG} = \chi^2_\mathrm{Base} - \chi^2_\mathrm{UV\ line} > 9$. 

Note that we compare the posterior predictive median value for the $\chi^2$, rather than the minimum $\chi^2$. We find that the best fit for our UV line-emitter candidates often occurs where one of the UV emission lines of consideration (e.g.\@ \CIV) resides on the edge of a filter, where the emission line boosting can be perfectly tuned to match the observed photometry, by adjusting the line strength and shifting the line accordingly through the low ($\lesssim 50$~\% maximum) throughput edge of the wide-band filter. We do not expect our UV line-emitter candidates to truly correspond to this edge-case scenario. Rather, this behaviour likely reflects the limitations of our modeling procedure, where we by design only implement a subset of UV emission lines. In practice, our UV line-emitting candidates may exhibit a network of UV emission lines, rather than e.g.\@ the \CIV, \ion{O}{III}], \CIII\ subset we assume, which will affect how the line boosting is distributed between the medium- and wide-band filters.

We further require our UV-line model to provide an improvement of fit over conventional models. For the \textsc{bagpipes} comparison, we again use the median $\chi^2$, requiring $\Delta \chi^2_\mathrm{BP} = \chi^2_\mathrm{BP} - \chi^2_\mathrm{UV\ line}$ > 9. For the \textsc{eazy} comparison, we instead use the minimum $\chi^2$ as this is the metric provided by \textsc{eazy}, requiring $\Delta \chi^2_\mathrm{EAZY} = \chi^2_\mathrm{EAZY} - \chi^2_\mathrm{UV\ line} > 9$ for both the \citet{Hainline2024} and \citet{Larson2023} template set. We note that our nebular-dominated model with UV lines consists of 8 free parameters (9 if DLA absorption is included), while the \textsc{bagpipes} model consists of 10 free parameters, with 17 and 19 free parameters for the \citet{Hainline2024} and \citet{Larson2023} template sets, respectively. 

Following this procedure using the carbon UV-line model, we identify 3 UV line-emitter candidates, with $\Delta \chi^2_\mathrm{med} = [12.4, 57.7, 14.2]$. The corresponding difference in Bayesian Information Criterion $\Delta\mathrm{BIC} = [7.1, 52.2, 9.7]$ and the difference in evidence $\Delta \ln Z = [3.9, 23.2, 6.0]$. Using the nitrogen UV-line model, or the carbon UV-line model with DLA absorption does not yield any additional candidates for our dataset, so we focus on the results of the simplest carbon models going forward. We acknowledge that there is ambiguity in the contribution of different species to the perceived photometric boost signal, and for simplicity attribute this to \CIV, \ion{O}{III}] and \CIII\ in the way specified by the model posteriors. Since we made simplifying assumptions about how the \OII\ and \NeIII\ emission is tied to \OIII\ $\lambda5007$, this will in turn affect how much line boosting is attributed to \ion{O}{III}] $\lambda\lambda1661, 1666$, which in turn could affect the inferred \CIV\ equivalent width.

We report the general and nebular emission properties of our 3 UV line-emitter candidates in Table~\ref{tab:candidates} and Table~\ref{tab:candidates2}, respectively. We show the SEDs of the 3 UV line-emitter candidates in Fig.~\ref{fig:candidates}. The observed photometry is shown in black, with the posterior predictive median spectrum and associated bandpass-averaged flux densities in blue for the carbon UV-line model including \CIV, \ion{O}{III}] and \CIII\ emission. Non-detections are displayed as downward arrows at the $3\sigma$ upper limit, and the SNR in 0.2~arcsec diameter circular apertures in the various filters is denoted. We highlight the positions of the \CIV, \ion{O}{III}] and \CIII\ lines in green, orange and red, respectively. The median inferred line equivalent widths are displayed, together with the posterior predictive median $\chi^2_\mathrm{med}$ and improvement of fit over the base model $\Delta\chi^2_\mathrm{med}$. Finally, RGB (F444W, F200W, F115W) cutouts are shown \citep[generated using Trilogy,][]{Coe2012}, spanning $2\times2$~arcsec, also displaying the JADES DR5 NIRCam ID \citep{Robertson2026} and median redshift inferred using the carbon UV-line model. We note that our candidates generally have very high SNR photometry, almost always exceeding SNR > 10, and even achieving SNR $\sim$ 20 (i.e.\@ reaching the noise floor in our SED-fitting procedures) in many cases. Moreover, the \CIV\ photometric boosts for the robust candidates 37142 and 463518 are notable, corresponding to extremely high $\mathrm{EW_\mathrm{C\ IV}} = 146, 83$~\AA\ respectively, though we note that there is some ambiguity on how much line boosting is attributed to \CIV\ vs.\@ \ion{O}{III}]. 

\begin{table*}
\begin{center}
\begin{tabular}{|c|c|c|c|c|c|}
\hline
ID & R.\@A.\@ & Dec.\@ & $z$ & $M_\mathrm{UV}$ & $R_\mathrm{e,\ F200W}$\\
 & & & & (mag) & (pc)\\
\hline
11457 & $53.02868$ & $-27.89301$ & $12.30^{+0.22}_{-0.22}$ & $-18.20^{+0.08}_{-0.09}$ & $75^{+21}_{-15}$\\
37142 & $53.06683$ & $-27.87294$ & $10.27^{+0.04}_{-0.06}$ & $-19.80^{+0.04}_{-0.04}$ & $64^{+4}_{-2}$\\
463518 & $52.98829$ & $-27.80250$ & $9.73^{+0.19}_{-0.15}$ & $-19.25^{+0.12}_{-0.13}$ & $155^{+28}_{-20}$\\
\hline
\end{tabular}
\caption{General properties of the 3 UV line-emitter candidates. Listed are the JADES DR5 ID, right ascension, declination, photometric redshift from the carbon UV-line model, absolute magnitude in the rest-frame UV $M_\mathrm{UV}$, and effective radius in F200W $R_\mathrm{e,\ F200W}$. Listed values correspond to the median, with error bars corresponding to the 16--84 percentiles.}
\label{tab:candidates}
\end{center}
\end{table*}

\begin{table*}
\begin{center}
\begin{tabular}{|c|c|c|c|c|c|c|c|c|c|}
\hline
ID & $\mathrm{EW_{C\ IV}}$ & $\mathrm{EW_{O\ III]}}$ & $\mathrm{EW_{C\ III]}}$ & $\log\, \xi_\mathrm{ion}$ & $\beta$ & $\chi^2_\mathrm{med}$ & $\Delta\chi^2_\mathrm{med}$ & $\Delta \mathrm{BIC}$ & $\Delta \ln Z$\\
 & (\AA) & (\AA) & (\AA) & (Hz~erg$^{-1}$) & & & & &\\
\hline
11457 & $53^{+25}_{-26}$ & $3^{+15}_{-2}$ & $16^{+20}_{-12}$ & $26.37^{+0.29}_{-0.20}$ & $-2.13^{+0.16}_{-0.16}$ & $29.6$ & $12.4$ & $7.1$ & $3.9$\\
37142 & $146^{+31}_{-27}$ & $10^{+9}_{-6}$ & $18^{+14}_{-11}$ & $26.22^{+0.10}_{-0.07}$ & $-2.10^{+0.08}_{-0.08}$ & $19.2$ & $57.7$ & $52.2$ & $23.2$\\
463518 & $83^{+29}_{-25}$ & $8^{+10}_{-5}$ & $21^{+29}_{-15}$ & $26.36^{+0.24}_{-0.14}$ & $-1.62^{+0.14}_{-0.12}$ & $19.1$ & $14.2$ & $9.7$ & $6.0$\\
\hline
\end{tabular}
\caption{Nebular line and continuum emission properties of the 3 UV line-emitter candidates. Listed are the JADES DR5 ID, the \CIV\ rest-frame equivalent width $\mathrm{EW_{C\ IV}}$, the \ion{O}{III}] rest-frame equivalent width $\mathrm{EW_{O\ III]}}$, the \CIII\ rest-frame equivalent width $\mathrm{EW_{C\ III]}}$, the ionising photon production efficiency $\xi_\mathrm{ion}$, the UV slope $\beta$, the median chi-squared statistic for the carbon UV-line model $\chi^2_\mathrm{med}$, the improvement in fit over the base model $\Delta \chi^2_\mathrm{med}$, the difference in Bayesian Information Criterion $\Delta \mathrm{BIC} = \mathrm{BIC_{Base}} - \mathrm{BIC_{UV\ line}}$, and the difference in evidence $\Delta \ln Z = \ln Z_\mathrm{UV\ line} - \ln Z_\mathrm{Base}$.} 
\label{tab:candidates2}
\end{center}
\end{table*}

\begin{figure}
\centering
\includegraphics[width=\linewidth]{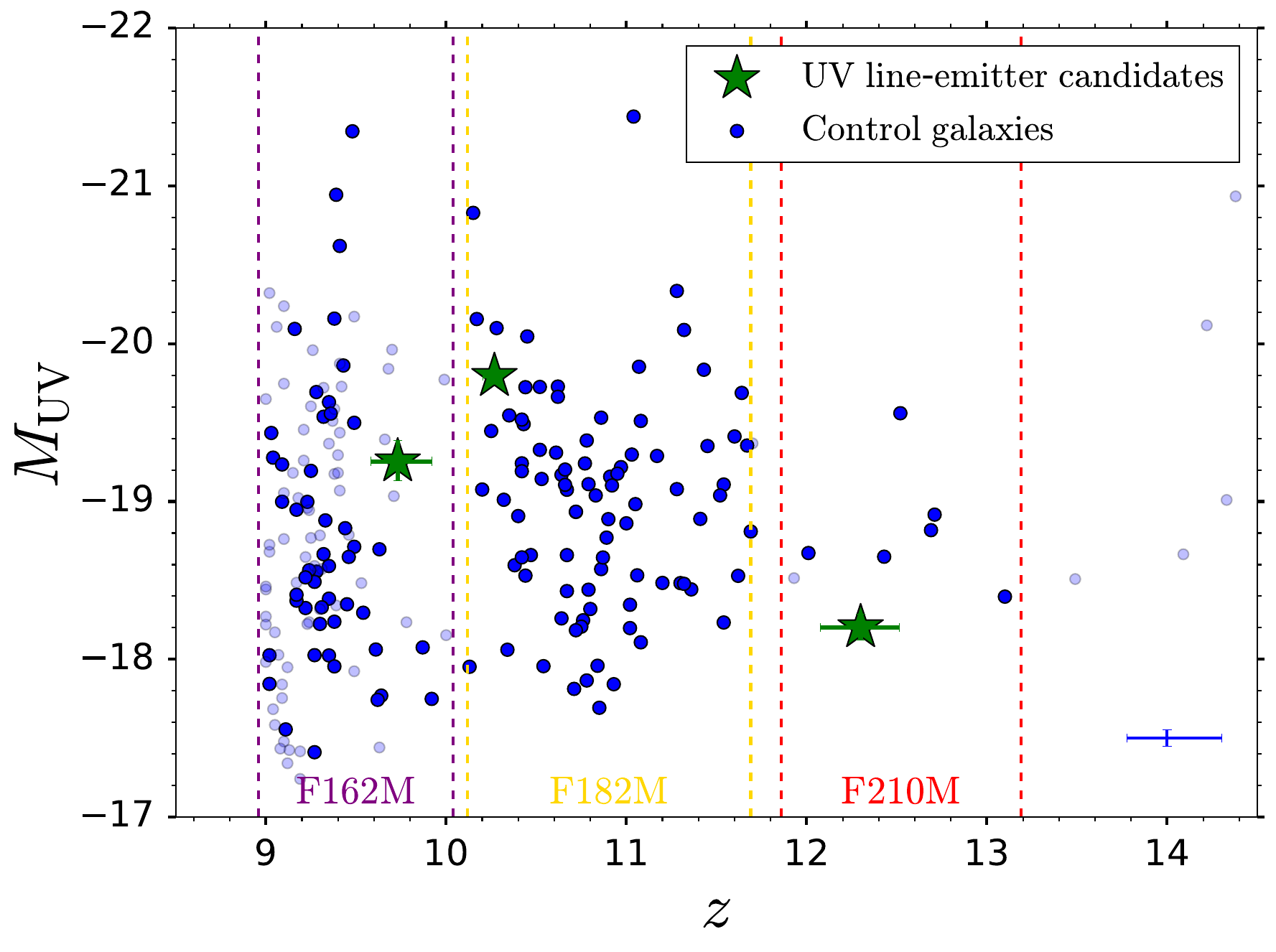}
\caption{Positions of our UV line-emitter candidates (green stars) in the absolute UV magnitude -- redshift $M_\mathrm{UV}\textrm{--}z$ plane, also showing the remainder of the $z > 9$ galaxy sample (`control' galaxies, blue dots). Coloured vertical dashed lines indicate the redshift intervals over which \CIV\ resides in a given medium-band filter (with edges defined by 50~\% of maximum filter throughput), displaying F162M (purple), F182M (yellow) and F210M (red). Galaxies without medium-band coverage in the filter tracing \CIV\ are denoted as faded blue circles. The median error bar for control galaxies is displayed in the bottom-right. The photometric identification of UV line-emitters (3/224 galaxies) is not reserved to the brightest sources.}
\label{fig:mag_z}
\end{figure}

\begin{figure}
\centering
\includegraphics[width=\linewidth]{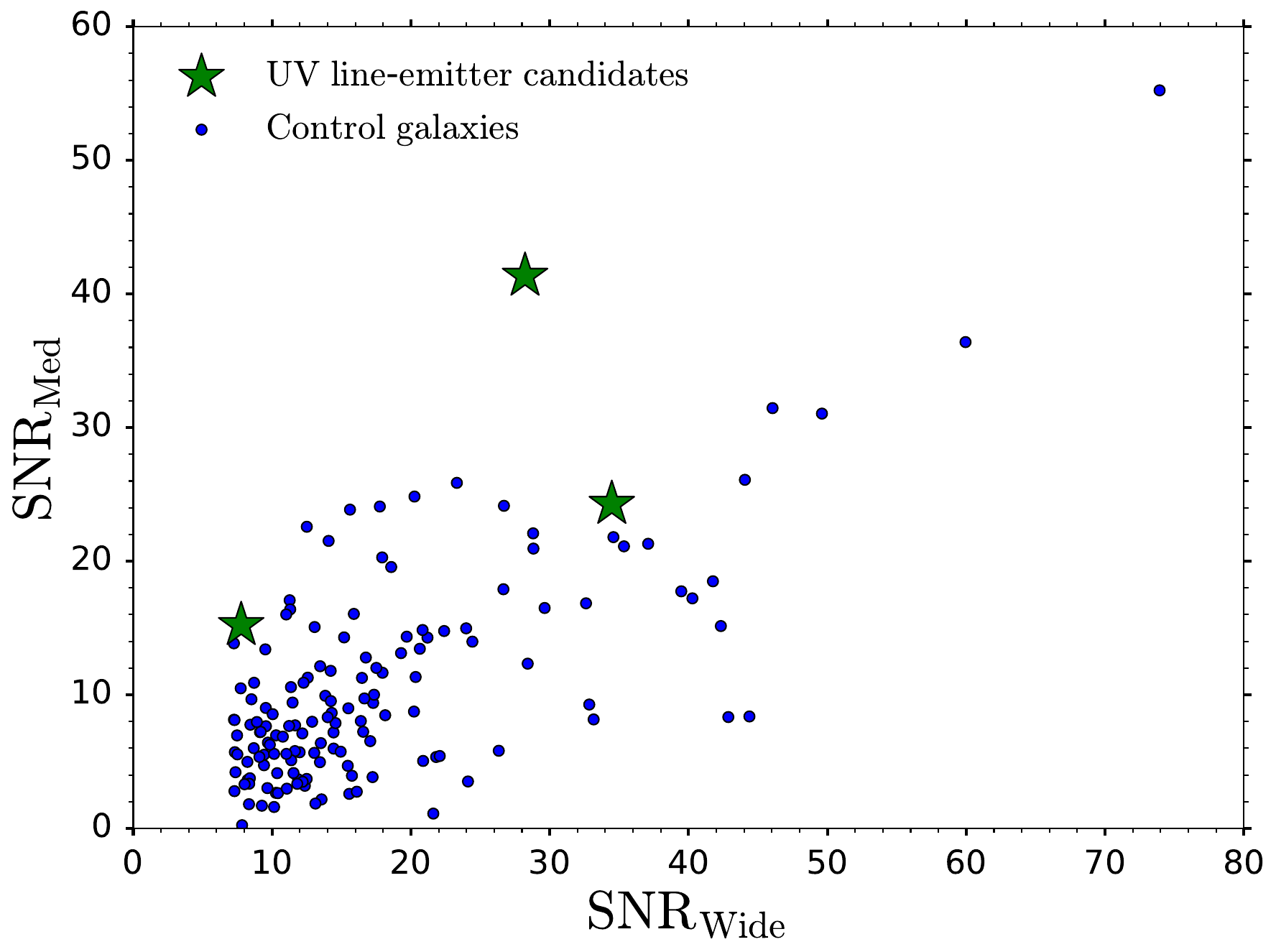}
\caption{Signal-to-noise ratios in the medium band tracing \CIV\ $\mathrm{SNR_{Med}}$ and the accompanying wide-band filter $\mathrm{SNR_{Wide}}$. Photometrically-identified UV line-emitters are exclusively found at high SNR, owing to the small photometric boosts by relatively low equivalent width lines (with respect to the optical) in the rest-frame UV. Deep medium-band imaging thus enables the identification of the highest equivalent width systems, efficiently guiding us towards the most extreme sites of early galaxy formation at $z > 7$.}
\label{fig:snr}
\end{figure}

To put our UV line-emitter candidates in context, we show their positions in the absolute UV magnitude--redshift $M_\mathrm{UV}\textrm{--}z$ plane in Fig.~\ref{fig:mag_z}, displayed as green stars,  with redshifts and absolute magnitudes from the carbon UV-line model fit. We also show the positions of the rest of the high-redshift galaxy sample (`control galaxies', blue circles), using instead the parameter values from the JADES DR5 \textsc{eazy} fits \citep{Hainline2026}. Coloured vertical dashed lines indicate the redshift intervals over which \CIV\ resides in the given medium-band filter (with edges defined by 50~\% of maximum throughput). Sources without a medium band tracing \CIV\ (due to a lack of filter coverage, or due to the redshift gaps in coverage) are shown in faded blue. We see that our UV line-emitters span a range of brightnesses $-20 < M_\mathrm{UV} < -18$, with our two strongest \CIV\ emitters (37142 and 463518) being rather bright, with $M_\mathrm{UV} = -19.8, -19.3$, respectively. Still, from Fig~\ref{fig:mag_z} alone, the photometric identification of UV line-emitters is not confined to the brightest sources, even though these may be expected to have relatively high signal-to-noise photometry. This is because the medium-band depth varies across the GOODS-S and GOODS-N fields, from roughly 1~h depth \citep[FRESCO,][]{Oesch2023}, to ${\sim}$7~h depth \citep[JADES, JEMS, JOF Dark Horse and OASIS,][]{Williams2023, DEugenio2026, Eisenstein2026, Looser2026a}, to ${\sim}30$~h depth \citep[JOF,][]{Eisenstein2025}. 

\begin{figure*}
\centering
\includegraphics[width=.475\linewidth]{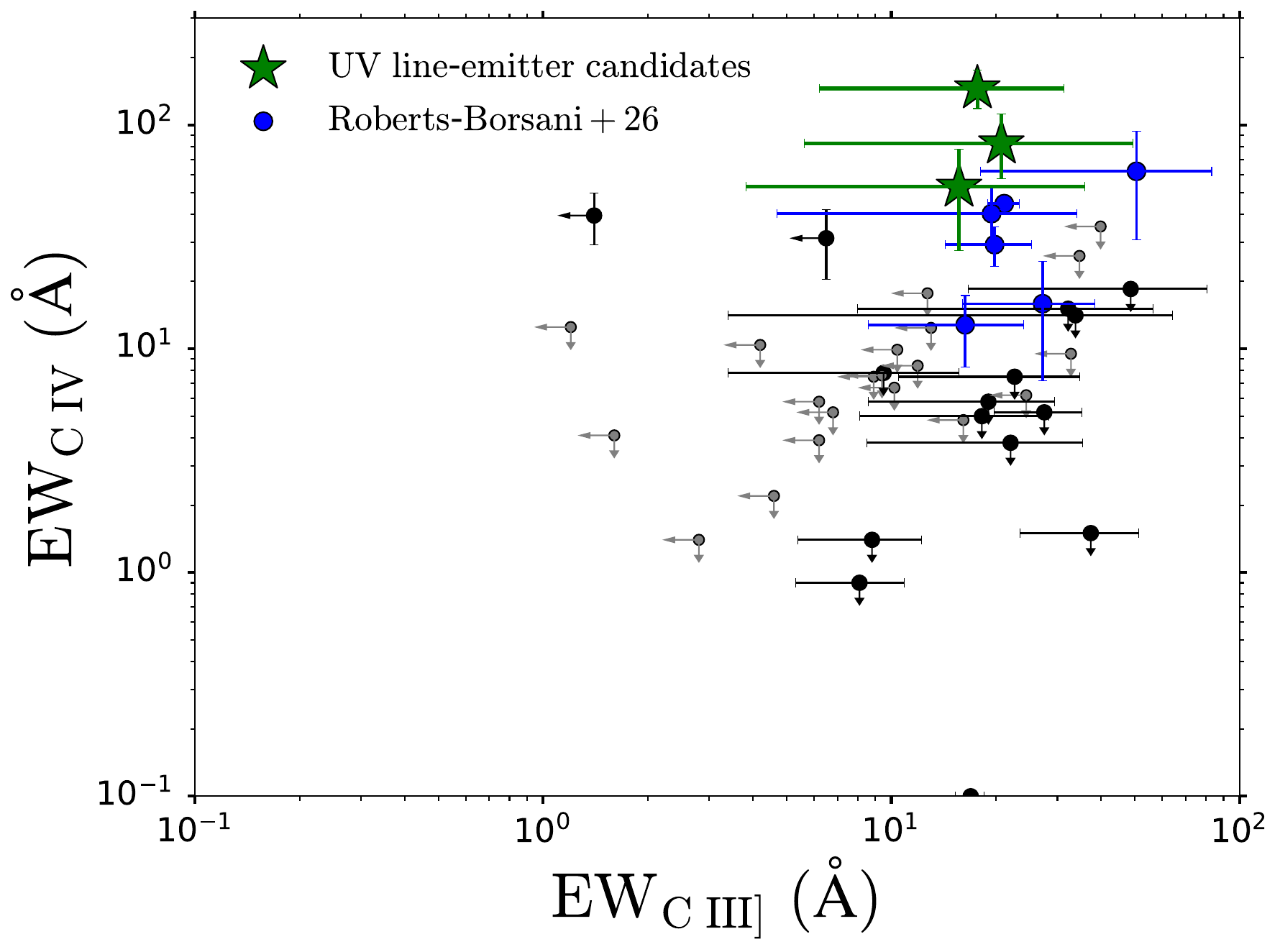} \hfill
\includegraphics[width=.475\linewidth]{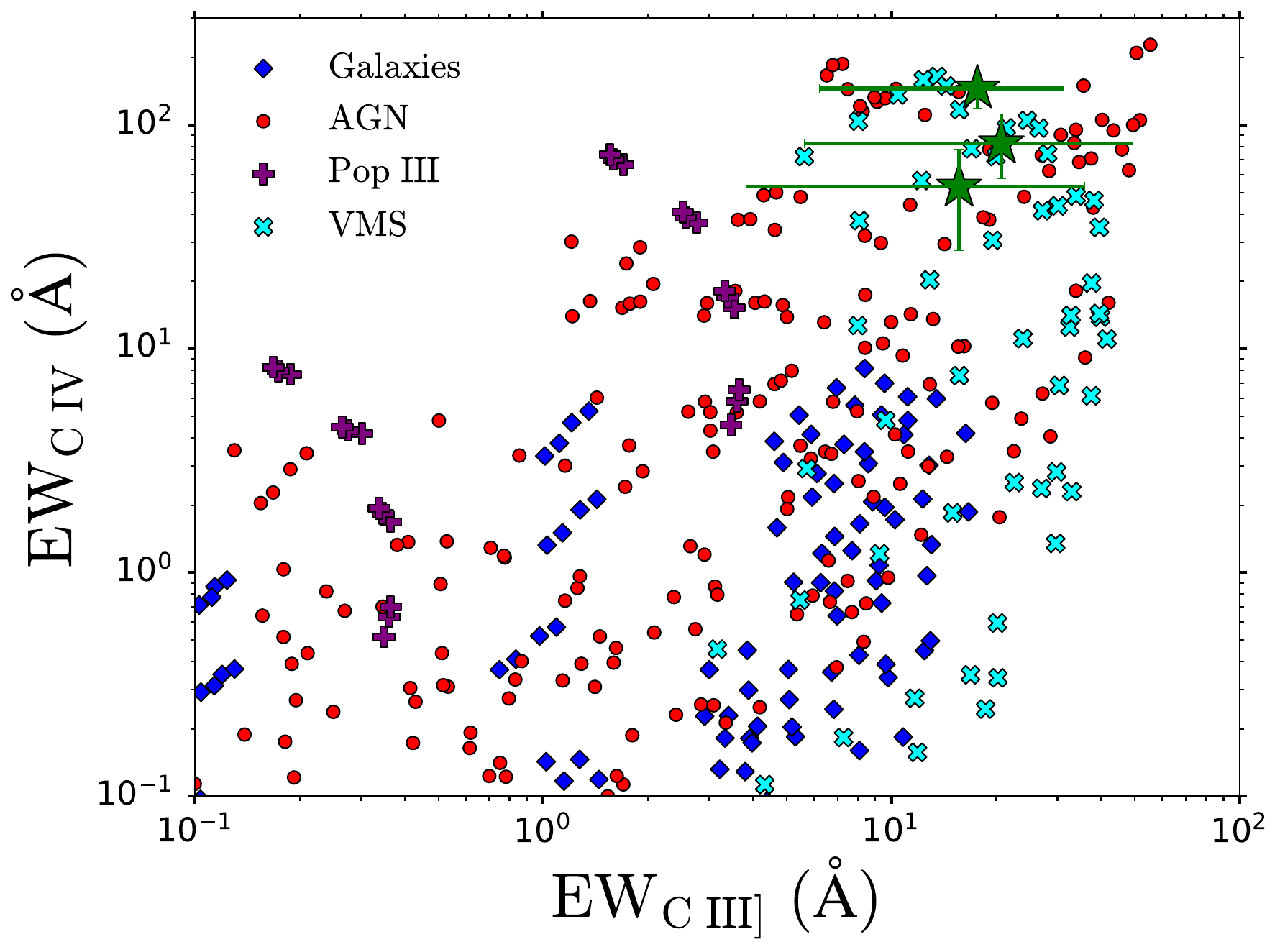}
\caption{\CIV\ and \CIII\ equivalent widths for our UV line-emitters (green stars). Left panel: Comparison against the compilation of $z > 10$ galaxies with NIRSpec PRISM spectroscopy from \citet{Roberts-Borsani2026}, showing sources with $>2\sigma$ detections in both lines (blue circles), a detection in one line (black) and non-detections in both lines (grey). If spectroscopically-confirmed, and if the UV line boosting is mostly attributable to \CIV, then our UV line-emitters are extreme, exceeding the highest \CIV\ equivalent widths surveyed spectroscopically with \emph{JWST} so far. Still, other emission lines could also contribute to the observed photometric excess, in which case the displayed carbon equivalent widths roughly correspond to upper limits. Right panel: Comparing against the photoionisation models from \citet{Nakajima2022} for regular galaxies (blue diamonds), AGN (red circles) and Pop III galaxies (a proxy for massive/top-heavy stellar populations, purple pluses), as well as the Very Massive Star models (`VMS', $Z=10^{-5}$ stellar population with $300~\mathrm{M}_\odot$ upper mass limit, cyan crosses) from \citet{Hawcroft2025}, our UV line-emitters demand the hard radiation fields from massive stars / AGN.}
\label{fig:ew}
\end{figure*}

In Fig.~\ref{fig:snr} we show the SNR in the medium band tracing \CIV\ and the accompanying wide-band filter (e.g.\@ F150W for F162M). Now it is evident that the photometric identification of UV line-emitting candidates is limited to the highest SNR sources. Thus while strong UV emission (3 candidates) may appear rare when considering the size of the full high-redshift galaxy sample (224 sources, so 1.3\%), it is relatively more common when limiting to the subset of sources with sufficiently high medium-band SNR. For example, there are 59 sources with $\mathrm{SNR_{Med}} > 10$, with strong UV line emission inferred for 5\% of the sample. Limiting to $\mathrm{SNR_{Med}} > 20$, the incidence rate rises further to 10\%, with 2/20 sources selected as UV line-emitters. This suggests that deep multi-filter medium-band imaging can efficiently identify strong UV line-emitters, particularly amongst the brighter galaxies at $z > 7$. The moderate inferred incidence rate also suggests that `blind' (i.e.\@ not targeting known UV line-emitter candidates) follow-up spectroscopy of $z > 9$ galaxies should frequently deliver detections of strong UV line emission, provided the observations are of sufficient depth. Still, medium-band imaging enables the identification of the highest equivalent width systems, thus efficiently guiding us towards the most extreme sites of primeval galaxy assembly at cosmic dawn.

\section{UV line-emitter properties} \label{sec:properties}

\subsection{Equivalent widths}

We now examine in more detail the UV line equivalent widths inferred for our UV line-emitter candidates, focusing on \CIV\ and \CIII. To put our photometric sample in context, we show the carbon equivalent widths measured for the compilation of $z > 10$ sources with PRISM spectroscopy from \citet{Roberts-Borsani2026} in the left panel of Fig.~\ref{fig:ew}. Sources with detections ($>2\sigma$) in both lines, in a single line, and upper limits (shown at $1\sigma$) in both lines are displayed as blue, black and grey circles, respectively. If spectroscopically confirmed, and if the UV line boosting is mostly attributable to \CIV\ as inferred from our modeling, then our UV line-emitter candidates (green stars) exhibit extreme \CIV\ equivalent widths, even exceeding the strongest emission surveyed spectroscopically so far with \emph{JWST}. Still, we again stress that the carbon equivalent widths need not be as high as shown, with the values inferred roughly corresponding to upper limits. The exact carbon equivalent widths depend on how different species contribute to the collective photometric boost signal, this in turn depending on the chemical abundance pattern, the ionisation state of the gas, and the redshift of the source. The same conditions that give rise to strong \CIV\ emission should also power strong \NIV\ and possibly even \ion{S}{IV} $\lambda\lambda 1393, 1402$ emission, provided these elements are sufficiently abundant in the gas, with even \ion{He}{II} $\lambda1640$ and \ion{O}{IV}] $\lambda\lambda 1397,1399$ emission possible for a sufficiently hard radiation field. Indeed, in addition to carbon emission with $\mathrm{EW}_\mathrm{C\ IV} = 36$~\AA\ and $\mathrm{EW}_\mathrm{C\ III]} = 17$~\AA, GHZ2 \citep{Castellano2024, Castellano2026} also exhibits nitrogen emission ($\mathrm{EW}_\mathrm{N\ IV]} = 9$~\AA\ and $\mathrm{EW}_\mathrm{N\ III]} = 6$~\AA), helium emission ($\mathrm{EW}_\mathrm{He\ II} = 8$~\AA), and oxygen + silicon emission ($\mathrm{EW}_\mathrm{O\ III]} = 14$~\AA\ and $\mathrm{EW}_\mathrm{Si\ II} = 6$~\AA, though \ion{S}{IV} + \ion{O}{IV}] is not detected). 

To better understand the physical origins of the (possibly) exceptionally strong \CIV\ emission, we compare against the equivalent width predictions from photoionisation models. We use the \citet{Nakajima2022} models, displaying the carbon line diagnostics for regular galaxies (using BPASS models of young stellar populations, blue diamonds), AGN (red circles) and Pop III galaxies (serving as a proxy for massive/top-heavy stellar populations, purple pluses) in the right panel of Fig.~\ref{fig:ew}. To supplement the Pop III models, we also include the Very Massive Star (VMS, cyan crosses) models from \citet{Hawcroft2025}. Generated using pySTARBURST99, the 1~Myr old `XMP' stellar population with stellar metallicity $Z = 10^{-5}$ and $300~\mathrm{M}_\odot$ upper mass limit is set as the input ionising source for \textsc{cloudy} \citep{Gunasekera2025} photoionisation modeling, adopting the same \textsc{cloudy} configuration as the \textsc{homerun} modeling procedure \citep[for details, see][]{Marconi2024, Moreschini2026}, noting the use of the \citet{Grevesse2010} abundance pattern, the \citet{Nicholls2017} C/O and N/O abundance scaling, and the use of the \citet{Kroupa2001} IMF. Here we show outputs spanning the $\log U = [-3.5, -3.0, -2.5, -2.0, -1.5, -1.0, -0.5]$, $\log(Z_\mathrm{gas}/\mathrm{Z}_\odot) = [-2.0, -1.75, -1.5, -1.25, -1.0, -0.75, -0.5, -0.25, 0.0]$ ionisation parameter--metallicity grid, with the gas density fixed at $n = 10^3$~cm$^{-3}$. It is worth noting that the equivalent width diagnostics hinge on the single population considered contributing solely to the continuum in the vicinity of the lines of interest. An additional continuum contribution, e.g.\@ from an older stellar population, would serve to decrease the line equivalent widths (though such a contribution would likely be relatively weak in the far ultraviolet, where the continuum is likely dominated by light from the young stellar population), but preserve the line ratios (if the population provides no line flux). 

We see that photoionisation by regular young stellar populations (blue diamonds) is incompatible with the high \CIV\ equivalent widths seen for our UV line-emitter candidates, as the ionising photons produced in this scenario are simply not energetic enough to triply ionise sufficient carbon, with maximum $\mathrm{EW_{C\ IV}} \sim 10$~\AA. The strong \CIV\ emission we infer therefore demands harder radiation fields, with the combined \CIV\--\CIII\ emission fully compatible with being powered by AGN. The AGN models that can simultaneously reproduce the strong \CIV\ ($\mathrm{EW_{C\ IV}} > 30$~\AA) and strong \CIII\ ($\mathrm{EW_{C\ III]}} > 10$~\AA) emission have the hardest ionising spectra, with power-law index $\alpha=-1.2$ (as opposed to the models with $\alpha = -1.6, -2.0$ that we also show in Fig.~\ref{fig:ew}) for $f_\nu \propto \nu^\alpha$ over the X-ray to optical, with gas-phase metallicity $Z_\mathrm{gas} \gtrsim 0.07~\mathrm{Z}_\odot$ (though we note the sparse sampling at low metallicity, with the next available model at $Z_\mathrm{gas} = 0.007~\mathrm{Z}_\odot$). Hence the high inferred \CIV\ + \CIII\ equivalent widths likely demand both early chemical enrichment and energetic photons, possibly originating from an AGN.

While the Pop III models achieve comparable $\mathrm{EW_{C\ IV}}$ to the observations, they cannot match the observed carbon equivalent width combination. However, it should be noted that the Pop III models available span a limited metallicity range, with Pop III stars radiating into $Z_\mathrm{gas} \approx [0, 0.01, 0.1]\%~\mathrm{Z}_\odot$ gas. Indeed, the \citet{Nakajima2018} models show that \CIV\ emission powered by Pop III stellar populations reaches a maximum equivalent width at ${\sim}0.1\textrm{--}0.2~\mathrm{Z}_\odot$, while the \CIII\ equivalent widths grow with increasing metallicity. Moreover, the carbon-to-oxygen abundance $\mathrm{C/O}$ in the models is assumed to scale with the oxygen abundance \citep{Dopita2006}, reflecting the secondary nucleosynthesis channel for carbon at high metallicity, with therefore low $\mathrm{C/O}$ at the metallicities considered. However, the Pop III nucleosynthesis pattern has been proposed to be carbon-enhanced, with $(\mathrm{C/O})_\mathrm{Pop\ III} \approx (\mathrm{C/O})_\odot$ in some cases, and evidence for this carbon enhancement has been seen in both very high-redshift galaxies \citep[$z \gtrsim 8$,][]{DEugenio2024, Pollock2026, Scholtz2026} and metal-poor systems \citep[$\sim1\%~\mathrm{Z}_\odot$,][]{Nakajima2026}. Moreover, the \citet{Nakajima2022} models are evaluated at $n=10^3$~cm$^{-3}$, but the two-photon continuum becomes heavily suppressed beyond the critical density ($n \sim 10^4$~cm$^{-3}$), resulting in a lower continuum level and thus higher UV line equivalent widths at higher density \citep{Maiolino2026, Ubler2026}. Indeed, utilising the VMS models \citep{Hawcroft2025}, which instead span a much broader gas-phase metallicity range ($0.01 < Z_\mathrm{gas}/\mathrm{Z}_\odot < 1$), we see that photoionisation by massive stars can in fact reproduce the extreme carbon equivalent widths inferred for our UV line-emitter candidates. Thus the hard radiation fields from AGN and massive stars are both compatible with the \CIV--\CIII\ emission seen in our candidates.

\subsection{Compactness}

\begin{figure}
\centering
\includegraphics[width=\linewidth]{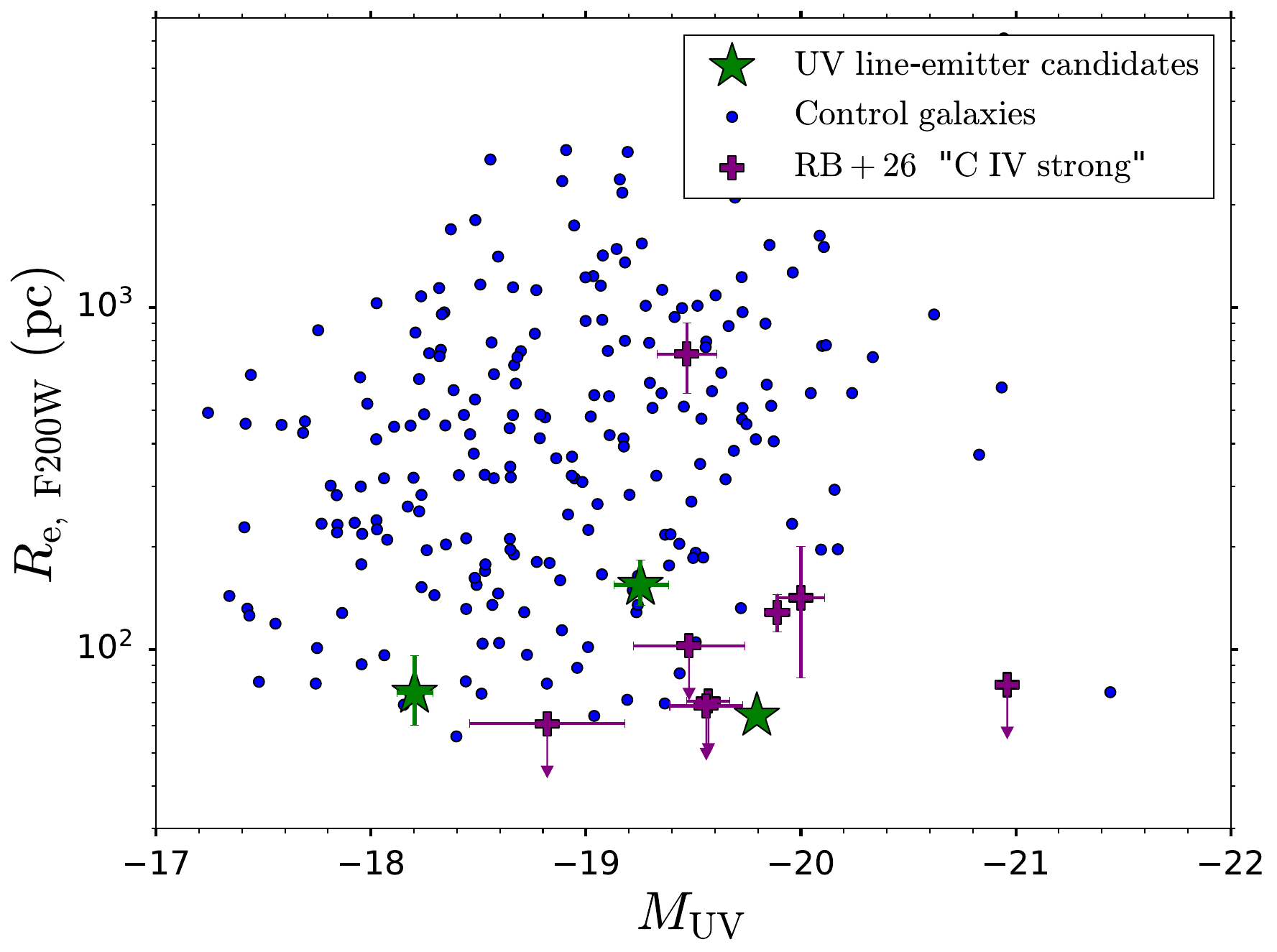}
\caption{Effective radius in the F200W filter $R_\mathrm{e,\ F200W}$ (approximately tracing rest-frame 1500~\AA\ at the redshift of our sample) against absolute magnitude in the UV $M_\mathrm{UV}$, displaying our UV line-emitter candidates (green stars) and the remainder of the $z > 9$ sample (`control galaxies', blue circles), and the subsample of $z > 10$ galaxies with $>2\sigma$ \CIV\ detections (``\CIV\ strong'', purple pluses) from \citet{Roberts-Borsani2026}. Our candidates are compact with $R_\mathrm{e,\ F200W} \lesssim 150$~pc, and perhaps an extreme young starburst and/or AGN may simultaneously be driving the strong UV line-emission and compact sizes. At $\mathrm{SNR_{Med}} > 20$, 2/8 compact ($R_\mathrm{e} < 200$~pc) sources are identified as UV line-emitter candidates, with $M_\mathrm{UV} = -19.8, -19.3$, so strong UV line-emission may be common in compact, bright $z > 9$ galaxies.}
\label{fig:sizes}
\end{figure}

We now discuss the UV sizes of our UV line-emitter candidates. For this, we utilise the JADES DR5 morphology catalogs from \citet{Carreira2026}. Briefly, the surface brightness profiles are modeled with single-component S\'ersic profiles \citep{Sersic1963, Sersic1968}, with Bayesian inference of galaxy structural parameters using \textsc{pysersic} \citep{Pasha2023}. We use the effective radii in the F200W filter $R_\mathrm{e,\ F200W}$, as this band traces the rest-frame UV in the vicinity of 1500~\AA\ over the redshift range spanned by our high-redshift galaxy sample. 

The inferred sizes for our UV line-emitter candidates (green stars) and the remainder of the high-redshift sample (`control galaxies', blue circles) are shown against the absolute UV magnitude $M_\mathrm{UV}$ in Fig.~\ref{fig:sizes}. We also show the subsample of ``\CIV\ strong'' galaxies from \citet{Roberts-Borsani2026}, which are $z > 10$ galaxies with $>2\sigma$ detections of the \CIV\ line in PRISM spectroscopy. We see that our UV line-emitter candidates are compact, with $R_\mathrm{e,\ F200W} = 64, 75, 155$~pc for the sample, corresponding to $\lesssim1$ pixel (0.03 arcsec) in the JADES imaging. The compact nature of our candidates is consistent with the findings of \citet{Roberts-Borsani2026}, who demonstrated that almost all of their ``\CIV\ strong'' sources exhibit small effective radii $\lesssim 100\textrm{--}150$~pc. This compactness could plausibly be attributable to a young starburst or AGN component that provides the hard radiation field powering the strong UV line emission, dominating the light profile of the source. 

In the context of strong nitrogen emission, which may be (partially) responsible for the notable UV line boosts inferred for our candidates, it has been suggested \citep{Harikane2025, Baker2026, Naidu2026, Thakurdesai2026} that there may be a connection between galaxy size and nitrogen emission (and other high ionisation lines) amongst the brighter $z > 9$ galaxies, with compact sources often being associated with high equivalent width $\mathrm{EW_{N\ IV]}} \gtrsim 10$~\AA\ emission. Indeed, \citet{Baker2026} suggest that it is the burstiness of star formation in high-redshift galaxies that establishes the connection, with central starbursts simultaneously driving small half light radii and strong UV line emission. Furthermore, by stacking NIRSpec spectra of compact and extended galaxies at $4 < z < 7$, \citet{Thakurdesai2026} demonstrate that compact galaxies typically exhibit elevated N/O and C/O abundance ratios with respect to extended galaxies, further suggesting a link between galaxy compactness and chemical enrichment pathways in the early Universe. Focusing now on our sample of $z > 9$ galaxies, and restricting to $\mathrm{SNR_{Med}} > 20$ in the medium band tracing \CIV, the signal-to-noise regime where we are most capable of identifying the photometric boost by UV emission lines, 8/20 sources are deemed to be compact, with effective radius $R_\mathrm{e,\ F200W} < 200$~pc. Remarkably 2/8 of these sources are identified as UV line-emitters (37142, 463518), suggesting a high incidence rate of strong UV emission in compact $z > 9$ galaxies, further noting that these two sources are relatively UV-bright, with $M_\mathrm{UV} = -19.8, -19.3$, respectively. Thus, in the absence of high SNR medium-band photometry, a viable strategy for selecting plausible strong UV line-emitters for spectroscopic follow-up could be to target compact, bright $z > 9$ galaxies \citep[in the context of nitrogen-emitters, see also][]{Schaerer2024}.

\subsection{Nebular continuum emission}

\begin{figure}
\centering
\includegraphics[width=\linewidth]{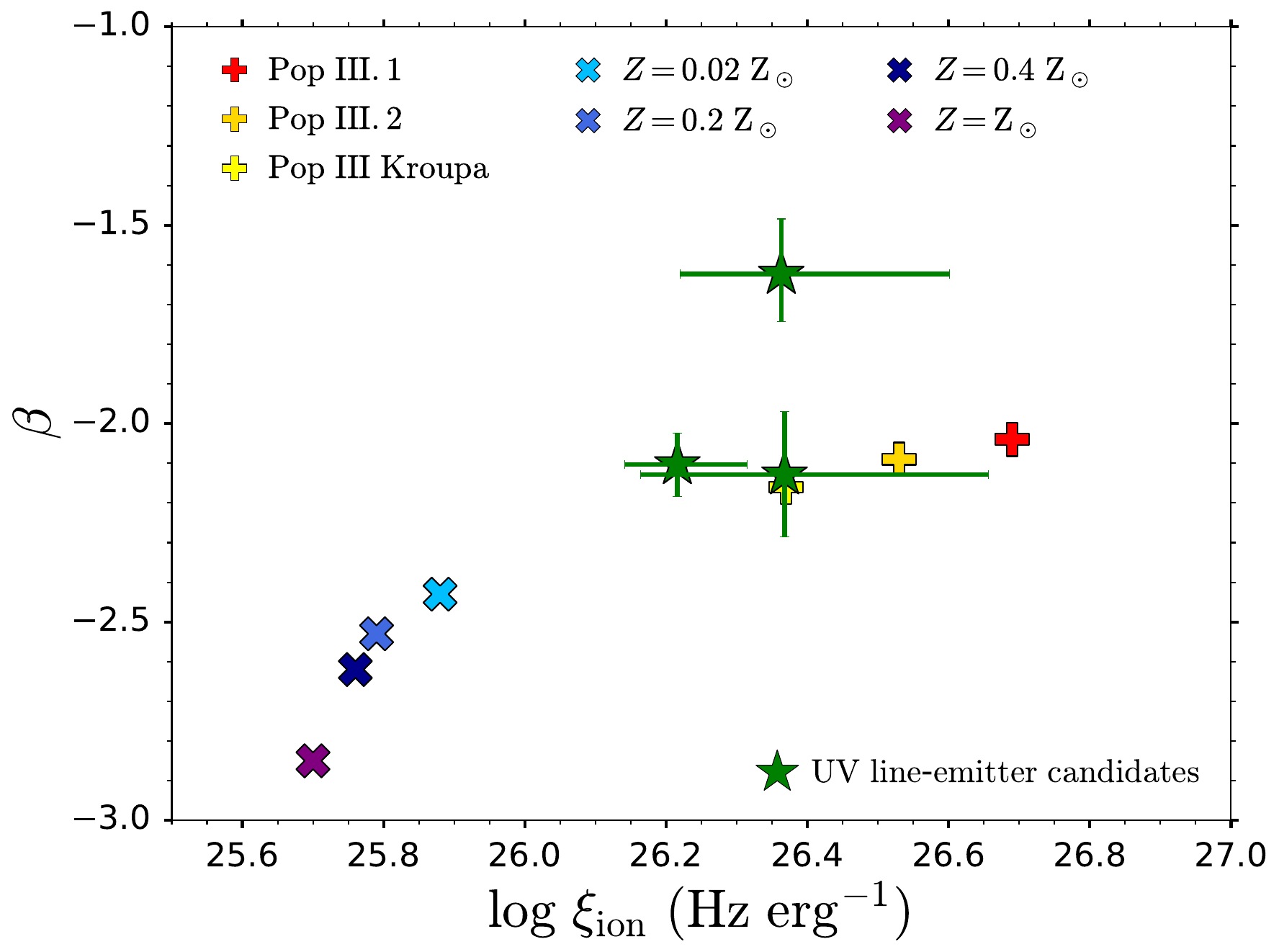}
\caption{The strength and shape of the nebular continuum emission, characterised by the ionising photon production efficiency $\xi_\mathrm{ion}$ and the UV slope $\beta$, respectively, showing our UV line-emitter candidates (green stars), as well as \citet{Zackrisson2011} spectral models for Pop III (pluses) and metal-enriched galaxies (crosses). $\xi_\mathrm{ion}$ tends to increase with decreasing metallicity (covering $Z = [0, 0.02, 0.2, 0.4, 1]~\mathrm{Z}_\odot$) and an increasingly more top-heavy IMF (with typical Pop III star mass of $M_* \sim [1, 10, 100]~\mathrm{M}_\odot$ for the Pop III Kroupa, Pop III.2, Pop III.1 models, respectively), resulting in a gradual reddening of the UV slope. The very high ionising photon production efficiencies inferred for our candidates are comparable to those seen in metal-free or top-heavy stellar populations, consistent with the hard radiation fields inferred to power the strong UV line emission.}
\label{fig:xi_ion_beta}
\end{figure}

Now we consider the nebular continuum emission in our UV line-emitter candidates, discussing both its strength and shape, characterised by the ionising photon production efficiency $\xi_\mathrm{ion}$ and UV slope $\beta$, respectively, showing these parameters in Fig.~\ref{fig:xi_ion_beta}. As a reminder, $\xi_\mathrm{ion}$ controls the strength of the nebular continuum emission in our nebular-dominated model, while $\beta$ is inferred from a power-law fit using \textsc{lmfit} \citep{Newville2016} to the UV continuum between 1500--3000~\AA\ for each posterior sample (masking the UV lines). We also show the corresponding values for the \citet{Zackrisson2011} spectral models for Pop III (pluses) and metal-enriched galaxies (crosses). Here $\xi_\mathrm{ion}$ is determined from the stellar model, while $\beta$ is determined from the stellar+nebular emission model. The Pop III models span a range of IMFs, from very top-heavy (`Pop III.1', with typical Pop III star mass $M_*\sim100~\mathrm{M}_\odot$, red), to intermediate (`Pop III.2', $M_* \sim 10~\mathrm{M}_\odot$, dark yellow), to a regular IMF (`Pop III Kroupa', $M_* \sim 1~\mathrm{M}_\odot$, light yellow). The metal-enriched models span $Z = [0.02,\ 0.2,\ 0.4, 1]~\mathrm{Z}_\odot$, coloured light blue, blue, dark blue and purple, respectively.

For the \citet{Zackrisson2011} models, the ionising photon production efficiency $\xi_\mathrm{ion}$ tends to increase with decreasing metallicity and with an increasingly more top-heavy IMF, ranging from $\log\, (\xi_\mathrm{ion}/(\mathrm{Hz\ erg^{-1}})) = 25.7\textrm{--}26.7$, reflecting the higher ionising photon output of metal-poor, top-heavy stellar populations. The increasingly stronger nebular continuum contribution results in a gradual reddening of the UV slope, from $\beta=-2.85$ for the solar metallicity model, to $\beta = -2.05$ for the Pop III.1 model, reflecting the typically relatively red\footnote{We note that under extreme collisional enhancement of the two-photon continuum emission \citep[i.e.\@ very high $N_{2\gamma}$, demanding high \ion{H}{II} region temperatures and/or a non-negligible neutral fraction of hydrogen,][]{Trussler2026a}, the nebular continuum can in fact be blue (with $\beta < -2$) due to the blue slope of the two-photon continuum, dominating over the red slope of the free--free + free--bound emission in this exceptional scenario.}  slope of the nebular continuum (see Fig.~\ref{fig:ndg_components}) compared to the blue slope ($\beta \approx -3$) of the young stellar population that is powering it. We see that our UV line-emitter candidates are inferred to have very high ionising photon production efficiencies, with $\log\, (\xi_\mathrm{ion}/(\mathrm{Hz\ erg^{-1}})) = [26.37, 26.22, 26.36]$, also exhibiting relatively red UV slopes with $\beta = [-2.13, -2.10, -1.62]$. The strong, red nebular continuum emission approaches/exceeds that seen in metal-free or top-heavy stellar populations, with $\log\, (\xi_\mathrm{ion}/(\mathrm{Hz\ erg^{-1}})) = 26.37, 26.19$ for the Pop III Kroupa and \citet{Hawcroft2025} VMS model (with stellar metallicity $Z=10^{-5}$ and $300~\mathrm{M}_\odot$ upper mass limit), respectively, thus qualitatively consistent with the hard radiation fields inferred to power the strong UV line emission. 

\section{Prospects for identifying Pop III candidates} \label{sec:PopIII}

\subsection{SNR requirements}

We close by discussing the prospects for identifying Pop III candidates through the imprint of their characteristically strong \ion{He}{II} $\lambda1640$ emission on NIRCam medium-band photometry \citep{Trussler2023}. For this, we use the Pop III spectral models of \citet{Zackrisson2011} and \citet{Nakajima2022}, spanning a range of \ion{He}{II} $\lambda1640$ equivalent widths. The Pop III.1 and Pop III.2 models of \citet{Zackrisson2011}, corresponding to typical individual Pop III star masses of $M_\mathrm* \sim 100, \ 10~\mathrm{M}_\odot$, respectively, achieve $\mathrm{EW_{He\ II\ \lambda 1640}} = 50, \ 25$~\AA. Moreover, we also use the \citet{Nakajima2022} Pop III spectral model with the highest \ion{He}{II} $\lambda 1640$ equivalent width in our analysis (75~\AA), corresponding to a Salpeter IMF with $50\textrm{--}500~\mathrm{M}_\odot$ mass range. To push to even higher equivalent widths, we fit the aforementioned Pop III model spectra with our nebular-dominated base model, masking all emission lines in the rest-frame UV and optical. We increase the \ion{He}{II} $\lambda 1640$ equivalent width by reducing the continuum in the vicinity of the line, achieved by decreasing the two-photon continuum contribution by reducing the two-photon enhancement factor $N_{2\gamma}$, akin to increasing the density of the gas in the photoionisation modeling, resulting in collisional suppression of the two-photon emission \citep{Maiolino2026, Ubler2026}. Applying this procedure to the \citet{Zackrisson2011} Pop III.1 model, we obtain physically-motivated model spectra with [100, 125, 150, 175]~\AA\ \ion{He}{II} $\lambda 1640$ equivalent width. As the two-photon continuum emission for the Pop III.1 model cannot be further suppressed ($N_{2\gamma} \approx 0$) beyond this point, we obtain a model spectrum with 200~\AA\ equivalent width by applying this procedure to the \citet{Nakajima2022} spectral model. 

We then determine the level of data quality needed to reliably infer the presence of \ion{He}{II} $\lambda 1640$ emission in photometry. We generate synthetic photometry using the Pop III models set at $z=10$, adopting the [F150W, F200W, F277W, F356W, F444W] wide-band filters, and the [F162M, F182M, F210M, F335M, F410M] medium-band filters. We fit the photometry using our base model, and a UV-line model also including \ion{He}{II} $\lambda1640$ emission (achieved through including a $12 + \log(\mathrm{He^{++}/H})$ parameter in the fitting). We assume a fixed SNR for all the detection filters, using the true photometry (i.e.\@ not perturbed by noise) in the fitting procedure, and iteratively adjust the SNR to achieve $\Delta\chi^2_\mathrm{min}=9, 4$ between the base and UV-line models, corresponding to relatively robust and tentative \ion{He}{II} $\lambda1640$ detections, respectively. 

\begin{figure}
\centering
\includegraphics[width=\linewidth]{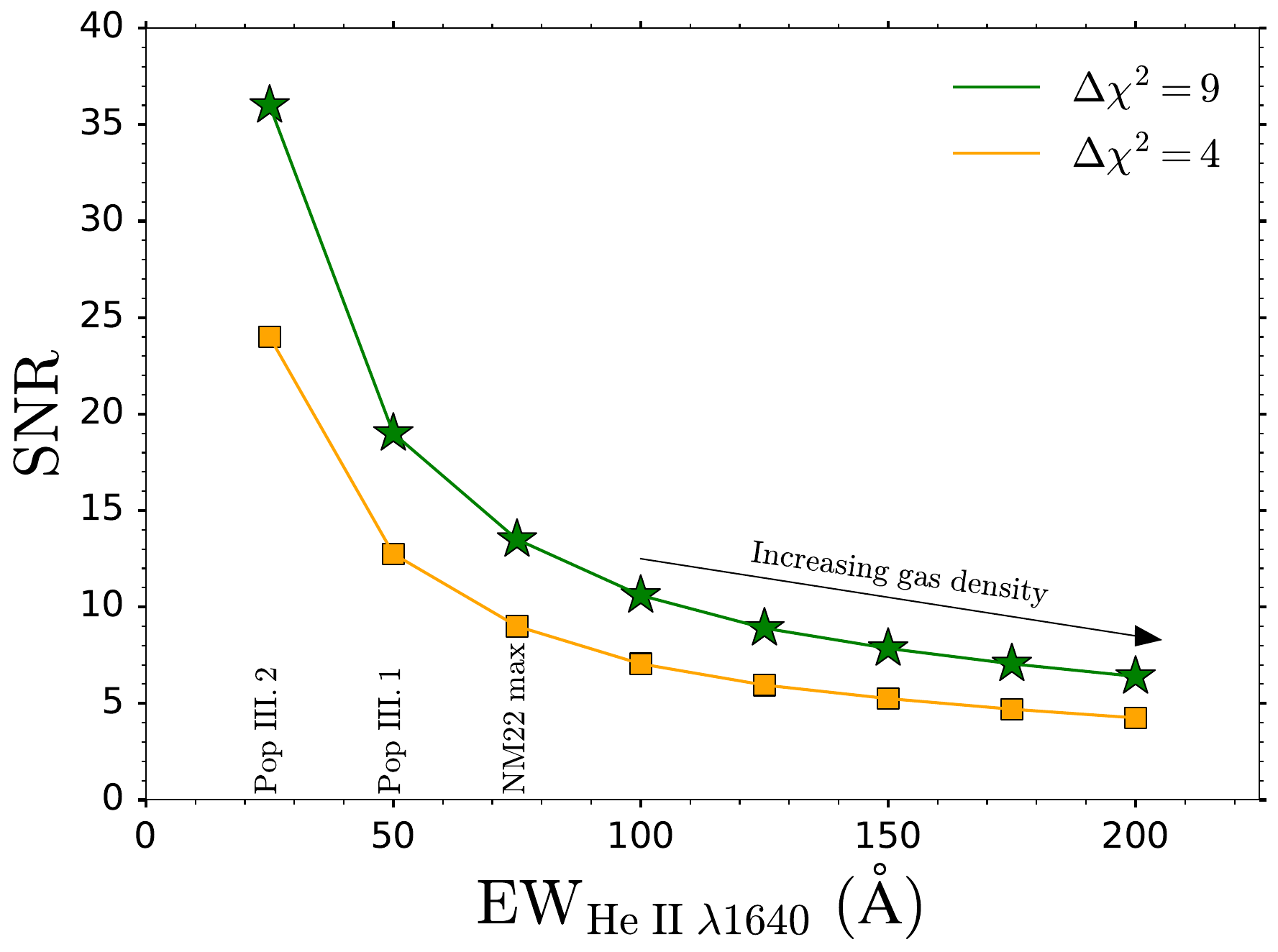}
\caption{The signal-to-noise ratio required for relatively robust ($\Delta \chi^2 = 9$, green) and tentative ($\Delta \chi^2 = 4$, orange) photometric detections of the \ion{He}{II} $\lambda1640$ line for various Pop III models at $z=10$, assuming [F150W, F200W, F277W, F356W, F444W] wide-band and [F162M, F182M, F210M, F335M, F410M] medium-band photometry. Robust photometric identifications will generally require very high $\mathrm{SNR} \approx 20$, unless in the high gas-density regime (where $\mathrm{SNR} \approx 10$ could suffice), with extremely high \ion{He}{II} $\lambda1640$ equivalent widths due to collisional suppression of the two-photon continuum emission. Still, photometrically distinguishing between UV line boosts driven by \ion{He}{II} $\lambda 1640$ emission from Pop III systems and metal-line (e.g.\@ \NIV, \CIV, \ion{O}{III}) emission from massive star/AGN systems will be challenging, with Pop III discoveries likely requiring spectroscopic follow-up of many candidates.}
\label{fig:popIII}
\end{figure}

We show the SNR required for relatively robust (green) and tentative (orange) photometric detections of the \ion{He}{II} $\lambda 1640$ line in Fig~\ref{fig:popIII}. The greater the line equivalent width, the more evident the photometric boosting, and so the lower the SNR required to reliably recognise this in photometric data. Unless in the extreme regime of very high \ion{He}{II} $\lambda 1640$ equivalent width due to high gas density, it is evident that $5\sigma$ detections will likely not suffice, demanding much deeper data. Assuming the more representative $\mathrm{EW_{He\ II\ \lambda 1640}} = 50$~\AA\ from the Pop III.1 model, robust detections will require $\mathrm{SNR} \approx 20$ photometry, challenging to achieve for low-mass Pop III systems at $z \sim 10$. Pushing to $\mathrm{EW_{He\ II\ \lambda 1640}} = 75$~\AA, tentative detections become achievable at SNR=10. However, if the \ion{He}{II} $\lambda1640$ emission is relatively weak at $\mathrm{EW_{He\ II\ \lambda 1640}} = 25$~\AA, as is the case for the Pop III.2 models, then only tentative detections are achievable even at SNR=20, typically the minimum noise floor imposed in SED-fitting. Robust detections in this regime will require an excellent understanding of the NIRCam flux calibration, demanding $\mathrm{SNR} \approx 36$. Using a subset of the [F162M, F182M, F210M] filters reduces constraints on the continuum and \ion{He}{II} $\lambda 1640$ line boosting, resulting in smaller $\Delta \chi^2$ between the models, reducing the evidence supporting the presence of \ion{He}{II} $\lambda 1640$. 

\subsection{Imaging depth requirements}

We now consider the imaging depth required to achieve such \ion{He}{II} $\lambda 1640$ detections in medium-band photometry. We assume the Pop III.1 model of \citet{Zackrisson2011}, which has absolute UV magnitude $M_\mathrm{UV} = -16.0$ for $M_* = 10^5~\mathrm{M}_\odot$. For reference, the Pop III.2 model instead has $M_\mathrm{UV} = -15.0$ for the same stellar mass. Placed at $z=10$, such a Pop III.1 system has $m_\mathrm{UV} = 31.5$, likely out of reach for blank-field imaging \citep[see e.g.\@][]{Perez-Gonzalez2023, Perez-Gonzalez2025, Robertson2024, Eisenstein2025}. Hence we assume an optimistic $M_* = 10^6~\mathrm{M}_\odot$, resulting in $m_\mathrm{UV} = 29.0$. NIRCam achieves roughly 28.5~AB~mag depth in 1~h of integration with e.g.\@ the F210M filter for a $D=0.2$ arcsec diameter circular aperture \citep{Pontoppidan2016}. A robust detection of \ion{He}{II} $\lambda1640$ demands SNR=20, corresponding to a $5\sigma$ depth limit of $m_\mathrm{AB}=30.5$~mag for our Pop III.1 source. Thus this will require a 40~h integration. Repeating this for the three medium-band filters will take 120~h, not also accounting for the additional wide-band coverage required. Combined with the very high $M_* = 10^6~\mathrm{M}_\odot$ assumed, the robust photometric detection of \ion{He}{II} $\lambda 1640$ emission in Pop III systems seems very challenging to achieve through blank-field imaging.

Hence we instead consider prospects on cluster fields, where we can leverage the flux density boost from strong gravitational lensing \citep{Vanzella2023, Vanzella2026, Fujimoto2025, Fujimoto2025b, Morishita2025, Willott2025, Li2026, Li2026b, Messa2026, Nakajima2026}. Assuming again the more realistic $M_* = 10^5~\mathrm{M}_\odot$, 4.5 mags of magnification are required to bring the $m_\mathrm{UV} = 31.5$ Pop III.1 source to 27.0~AB~mag, the $20\sigma$ limit in 1~h of imaging, corresponding to a magnification factor $\mu = 63$. Thus relatively shallow imaging of many clusters in the F162M, F182M, F210M medium bands could plausibly deliver a pathway to identifying genuine Pop III systems, hinging on fortuitous, very strong lensing. 

\subsection{Redshift requirements}

One outstanding challenge in the Pop III search is distinguishing between UV line boosts by \ion{He}{II} $\lambda1640$ and line boosts by the metal lines, such as \CIV. For photometric boosts in the F140M filter, \ion{He}{II} $\lambda 1640$ contributes at $7.12 < z < 8.02$, so a lack of \OIII\ $\lambda 5007$ emission in the F444W filter should be evident if genuinely a pristine system. For all other cases, i.e.\@ F162M and redder medium-band filters, separating \ion{He}{II} $\lambda 1640$ emission from e.g.\@ \CIV\ is much more challenging as \OIII\ redshifts out of the NIRCam spectral range. 

Since the \ion{He}{II} and \CIV\ lines have different wavelengths they enter the medium-band filters at different redshifts, so high SNR dropout filter photometry should in principle be able to distinguish between the two cases. However, DLA absorption can exaggerate photometric redshifts \citep{ArrabalHaro2023, Fujimoto2023, Finkelstein2024, Hainline2024, Heintz2024, Heintz2025, Heintz2026, Asada2025, Witten2025, Witstok2026}, causing a genuine \ion{He}{II} $\lambda 1640$ boost to potentially be mistaken for \CIV. On the other hand, \Lya\ line boosting can cause the photometric redshift to be underestimated, having the inverse effect. While we would expect the \Lya\ emission in UV line-emitters to be intrinsically strong \citep{Trussler2023}, with \Lya\ emitters at $z > 8$ often having strong UV lines \citep{Bunker2023, Tripodi2025, Witstok2025, Hu2026, Morishita2026, Whitler2026}, given the high IGM opacity to \Lya\ at these high redshifts \citep{Curtis-Lake2023, Umeda2026}, perhaps this \Lya\ line boosting is not a realistic concern, and \CIV\ or \NIV\ emitters would not mistakenly be identified as Pop III candidates. In general, redshift estimates are complicated by the reduction in dropout filter flux density (analogous to the DLA absorption) due to the continuum downturn from the two-photon and/or free--free + free--bound emission \citep{Trussler2026a}. The resulting lack of flux density, dependent on the exact nebular-dominated continuum shape, can mimic the \Lya\ break of sources with flatter continua at higher redshift. Hence our UV line-emitter candidates are systematically inferred to be at lower redshifts than would be inferred using \textsc{eazy} templates. 

Furthermore, \ion{He}{II} $\lambda1640$ and \ion{O}{III}] $\lambda\lambda1661, 1666$ are even closer in wavelength, so likely cannot be separated photometrically. The maximum $\mathrm{EW_{O\ III]}}$ achieved in the \citet{Nakajima2022} models is ${\sim}40$~\AA, thus overlapping closely with the expected \ion{He}{II} $\lambda1640$ equivalent widths for Pop III systems. However, if accompanied by strong \CIV\ and/or \NIV\ boosts, then at certain redshifts these can be distributed across different medium-band filters, perhaps a recognisable pattern. 

Thus while medium-band imaging can greatly aid in the identification of extreme massive star / AGN systems in the early Universe, these same systems hinder the Pop III search. Pop III discoveries will therefore be challenging, likely requiring a substantial follow-up effort of many UV line-emitter candidates. 

\section{Conclusions} \label{sec:conclusions}

We conduct a photometric search for signatures of massive star formation / AGN activity at $z > 9$ across the GOODS-S and GOODS-N fields, utilising the JADES DR5 photometric catalog of high-redshift galaxies. Tracing hard radiation fields, we identify the photometric boost by strong UV lines on NIRCam photometry, made possible by the deep JADES medium-band imaging. Our key results are as follows. 

We develop nebular-dominated spectral models to identify UV line-emitting candidates, as these are expected to exhibit strong nebular line and continuum emission. Starting from the power-law continuum emission from the ionising source (assuming fixed $\beta = -3$, so consistent with young stellar populations), we freely vary the normalisation of the nebular continuum emission in the fitting process, corresponding to a range of possible ionising photon production efficiencies $\xi_\mathrm{ion}$, thus flexibly tracing different possible IMFs. We further account for possible enhancement/suppression of the two-photon continuum emission, attributable to collisional excitation in hot gas, and collisional de-excitation in dense gas, respectively, resulting in a large diversity in possible nebular continuum spectral shapes. We identify UV line-emitter candidates by a notable improvement in quality of fit (measured by $\Delta \chi^2 > 9$, the difference in $\chi^2$ between the two models) when including UV lines (nominally \CIV, \ion{O}{III}] and \CIII) in the model spectra, thus likely indicating the presence of photometric boosts in the data. Applying this fitting procedure to GHZ2, a bright, strong UV line-emitter at $z = 12.34$, we establish that high SNR medium-band photometry is necessary to reliably identify the subtle imprint of strong UV lines on photometric data. Out of the parent sample of 224 galaxies at $z > 9$, we identify 3 UV line-emitter candidates, spanning $-20 < M_\mathrm{UV} < -18$. Found exclusively at high SNR in the medium band tracing \CIV, our UV line-emitter candidates constitute 5\% and 10\% of galaxies with $\mathrm{SNR_{Med}} > 10,\ 20$, respectively.

Our UV line-emitter candidates are inferred to exhibit strong \CIV\ emission, with $\mathrm{EW_{C\ IV}} = 53,\ 146,\ 83$~\AA. If spectroscopically confirmed, and fully attributable to carbon emission, then these systems are extreme, exceeding the highest \CIV\ equivalent widths surveyed spectroscopically with \emph{JWST} at $z > 10$ so far. This extreme line emission indicates hard radiation fields, demanding both early chemical enrichment and the energetic ionising photons from massive stars / AGN, and is qualitatively consistent with the very high ionising photon production efficiencies inferred $\log\, (\xi_\mathrm{ion}/(\mathrm{Hz\ erg^{-1}})) = [26.37, 26.22, 26.36]$, powering strong, red nebular continuum emission with $\beta = [-2.13, -2.10, -1.62]$. Furthermore, we find that our candidates are compact with $R_\mathrm{e,\ F200W} \lesssim 150$~pc, which is consistent with spectroscopic observations, with high equivalent width \CIV\ and/or \NIV\ emission often seen in small effective radius systems. Thus an extreme young starburst and/or AGN may simultaneously be driving the strong UV line emission and compact sizes seen in our UV line-emitter candidates. Restricting to $\mathrm{SNR_{Med}} > 20$ in the medium band tracing \CIV, the signal-to-noise regime where we are most effective at identifying the photometric boost by UV emission lines, we find that 2/8 compact ($R_\mathrm{e} < 200$~pc) sources are identified as UV line-emitters. As these two sources are relatively UV-bright, with $M_\mathrm{UV} = -19.8, -19.3$, strong UV emission may be common in compact, bright $z > 9$ galaxies.

Finally, we investigate the prospects for identifying Pop III candidates through the imprint of their characteristically strong \ion{He}{II} $\lambda1640$ emission on medium-band photometry. Assuming a nominal $\mathrm{EW_{He\ II\ \lambda 1640}} = 50$~\AA, corresponding to a Pop III.1 system with typical Pop III star mass $M_* \sim 100~\mathrm{M}_\odot$, we find that a robust ($\Delta \chi^2 = 9$) identification of the photometric boost by \ion{He}{II} $\lambda 1640$ demands exceptional data quality, with $\mathrm{SNR} \approx 20$. It is only with extremely high \ion{He}{II} $\lambda1640$ equivalent widths ($\gtrsim 100$~\AA), made possible by dense-gas conditions reducing the two-photon continuum emission through collisional de-excitation of the 2s state, that robust detections are possible at $\mathrm{SNR} = 5\textrm{--}10$. It is very challenging to achieve $20\sigma$ detections in blank fields, requiring $\sim 100$~h of medium-band imaging per NIRCam pointing, even when assuming a very optimistic $M_* = 10^6~\mathrm{M}_\odot$ Pop III stellar mass. Extensive medium-band imaging of cluster fields seems a more promising pathway, where $20\sigma$ detections are possible for $M_* = 10^5~\mathrm{M}_\odot$ systems even within 1~h of imaging per filter, through fortuitous strong gravitational lensing with magnification $\mu \approx 60$. Still, distinguishing between photometric boosts by \ion{He}{II} $\lambda1640$ emission from Pop III systems, and metal-line emission (e.g.\@ \CIV, \NIV) from massive star systems / AGN will be difficult. In principle, as these lines enter the medium bands at different redshifts, the corresponding dropout strengths will be different, so could be a basis to tell these systems apart. In practice, DLA absorption, \Lya\ line boosting, and the continuum downturn from two-photon emission all complicate the redshift interpretation. Hence substantial follow-up efforts will likely be required to confirm genuine Pop III systems. 

Thus imaging can efficiently guide us towards extreme sites of galaxy formation at cosmic dawn, revealed through the blueprint of primeval galaxy assembly: hard radiation fields powered by the first stars and black holes. Follow-up spectroscopy of UV line-emitter candidates will deliver unprecedented insights into the nature of the first stars and black holes, established through the strong nebular emission from the nascent, primordial gas clouds into which they radiate. Dedicated medium-band imaging campaigns, succeeded by large spectroscopic surveys, therefore open the avenue for discovering Pop III systems with \emph{JWST}. 

\section*{Acknowledgements}

JAAT acknowledges support from the Simons Foundation and \emph{JWST} programs 2959 and 3215. Support for programs 2959 and 3215 was provided by NASA through a grant from the Space Telescope Science Institute, which is operated by the Association of Universities for Research in Astronomy, Inc., under NASA contract NAS 5-03127. DJE is supported as a Simons Investigator and by \emph{JWST}/NIRCam contract to the University of Arizona, NAS5-02105.  Support for program 3215 was provided by NASA through a grant from the Space Telescope Science Institute, which is operated by the Association of Universities for Research in Astronomy, Inc., under NASA contract NAS 5-03127. WMB gratefully acknowledges support from DARK via the DARK fellowship. This work was supported by a research grant (VIL54489) from VILLUM FONDEN. AJB acknowledges funding from the "FirstGalaxies" Advanced Grant from the European Research Council (ERC) under the European Union’s Horizon 2020 research and innovation programme (Grant agreement No. 789056). AJC gratefully acknowledges support from the Cosmic Dawn Center through the DAWN Fellowship. The Cosmic Dawn Center (DAWN) is funded by the Danish National Research Foundation under grant No. 140. CC acknowledges support from the \emph{JWST}/NIRCam Science Team contract to the University of Arizona, NAS5-02105, and \emph{JWST} Programs 3215 and 5015. CJC acknowledges support from the ERC Advanced Investigator Grant EPOCHS (788113). MC acknowledges financial support from the ASI–INAF Agreement No. 2025-6-HH.0 for the project ``Attività scientifiche propedeutiche alla partecipazione alla missione PRIMA del JPL/NASA''. QD acknowledges support from a PhD studentship awarded by Trinity College, University of Cambridge. TJL gratefully acknowledges support from the Swiss National Science Foundation through a SNSF Mobility Fellowship and from the NASA/JWST Program OASIS (PID 5997). PR acknowledges support from the University of Texas at Austin Cosmic Frontier Center. BER acknowledges support as a Distinguished Visitor at the Institute of Astronomy at the University of Cambridge. ST acknowledges support by the Royal Society Research Grant G125142. The research of CCW is supported by NOIRLab, which is managed by the Association of Universities for Research in Astronomy (AURA) under a cooperative agreement with the National Science Foundation. JW gratefully acknowledges support from the Cosmic Dawn Center through the DAWN Fellowship. The Cosmic Dawn Center (DAWN) is funded by the Danish National Research Foundation under grant No. 140.

This work is based on observations made with the NASA/ESA \emph{Hubble Space Telescope} (\emph{HST} and NASA/ESA/CSA \emph{James Webb Space Telescope} (\emph{JWST}), obtained from the Mikulski Archive for Space Telescopes (MAST) at the Space Telescope Science Institute (STScI), which is operated by the Association of Universities for Research in Astronomy, Inc., under NASA contract NAS 5-03127 for \emph{JWST}, and NAS 5–26555 for \emph{HST}. JADES DR5 includes NIRCam data from \emph{JWST} programs 1176, 1180, 1181, 1210, 1264, 1283, 1286, 1287, 1895, 1963, 2079, 2198, 2514, 2516, 2674, 3215, 3577, 3990, 4540, 4762, 5398, 5997, 6434, 6511, and 6541. The authors acknowledge the teams of programs 1895, 1963, 2079, 2514, 3215, 3577, 3990, 6434 and 6541 for developing their observing program with a zero-exclusive-access period. Some of the spectroscopic data products presented herein were retrieved from the Dawn JWST Archive (DJA). These DJA spectroscopic products were produced using msaexp \citep{Brammer2023}. DJA is an initiative of the Cosmic Dawn Center (DAWN), which is funded by the Danish National Research Foundation under grant DNRF140.

This research made use of Astropy,\footnote{http://www.astropy.org} a community-developed core Python package for Astronomy \citep{Astropy2013, Astropy2018, Astropy2022}. We further acknowledge use of the \textsc{matplotlib} \citep{Matplotlib2007}, \textsc{numpy} \citep{Numpy2020}, \textsc{pandas} \citep{Pandas2022} and \textsc{specutils} \citep{Specutils2019} packages.

\section*{Data Availability}

The \emph{JWST}/NIRCam imaging data, photometry and high-redshift catalog used in this work are publicly available through the JADES Data Release 5 (DR5), see \citet{Johnson2026}, \citet{Robertson2026} and \citet{Hainline2026}. Any remaining data underlying the analysis in this article will be shared on reasonable request to the first author.



\bibliographystyle{mnras}
\bibliography{main.bib} 






\bsp	
\label{lastpage}
\end{document}